\documentclass{aa}

\usepackage{graphicx}
\usepackage{txfonts}
\usepackage{subcaption}
\usepackage{lscape}
\usepackage{placeins}

\begin{document}

   \title{The QUBRICS Collection of the most luminous quasars at $2.5<z \leq 5$}

\titlerunning{The QUBRICS Quasar Collection}
   \authorrunning{S.Cristiani et al.}

   \author{S. Cristiani\inst{1,2,3},
          K. Boutsia   \inst{4},
          G. Calderone     \inst{1},
          F. Chiti Tegli \inst{7},
          F. Guarneri    \inst{5,1},
          A. Grazian        \inst{6},
          M. Porru  \inst{1},
          K. Aroonrueang \inst{8,1},
          G. Cupani \inst{1},
          C. Feruglio \inst{1},
          F. Fontanot \inst{1},
          R. Pallikkara \inst{9,1},
          A. Travascio \inst{1},
          A. Trost \inst{1, 8, 3},
          V. D'Odorico \inst{1}
        }

   \institute{
    INAF--Osservatorio Astronomico di Trieste, Via G.B. Tiepolo, 11, 34143 Trieste, Italy
     \and
     IFPU--Institute for Fundamental Physics of the Universe, via Beirut 2, 34151 Trieste, Italy
     \and
     INFN--National Institute for Nuclear Physics, via Valerio 2, 34127 Trieste, Italy
     \and
     Cerro Tololo Inter-American Observatory/NSF NOIRLab, Casilla 603, La Serena, Chile
     \and
     Hamburger Sternwarte, Universit\"at Hamburg, Gojenbergsweg 112, 21029 Hamburg, Germany
    \and
     INAF--Osservatorio Astronomico di Padova, Vicolo dell'Osservatorio 5, 35122 Padova, Italy
    \and
    Max-Planck-Institut f\"ur Astronomie, K\"onigstuhl 17, D-69117 Heidelberg, Germany
    \and
    Scuola Internazionale Superiore di Studi Avanzati (SISSA), Via Bonomea 265, 34136 Trieste, Italy
    \and
    Dipartimento di Fisica, Universit\`a degli Studi di Trieste, Via A. Valerio 2, 34127 Trieste, Italy
}
   \date{Received 30 September 2026 / Accepted 10 December 2026}

\abstract
{The most luminous quasars provide constraints on supermassive black hole growth and quasar luminosity function evolution. Their study requires large-area samples with well-characterized completeness and multiwavelength information.}
{We present the QUBRICS Collection of luminous quasars at $2.5<z\leq5.0$ and use it to measure the bright end of the quasar luminosity function, the incidence of strong gravitational lensing and the radio and X-ray properties of the sample.}
{We compiled 1054 catalog entries representing 1053 spectroscopically confirmed quasars with $M_{1450}\leq-27.7$ and $|b|>30\degr$. Absolute magnitudes were derived using survey-dependent passbands; lensed systems were corrected for macro-magnification. The bright-end luminosity function was fitted directly to the unbinned $(M_{1450},z)$ distribution using an inhomogeneous Poisson likelihood. Radio properties combine RACS-mid and VLASS measurements; X-ray properties were derived from eRASS:3 detections and upper limits using censored statistical methods.}
{The bright end is well described by a single slope $\beta=-3.84\pm0.09$ over $2.5<z \leq 5.0$, with no significant evolution.
The global fit gives $\log_{10}\Phi(M_{1450}=-28.1,z=3.5)=-8.715\pm0.014$, with $\Phi$ expressed in ${\rm Mpc}^{-3}\,{\rm mag}^{-1}$, declining by a factor $\sim 3.3$ from $z\simeq2.75$ to $z\simeq4.5$, with mild evolution up to $z\simeq3.5$ followed by a sharper decline. Nine strongly lensed systems are identified (raw fraction $0.85\%$). The radio-loud fraction is $7.37\%$, with no significant dependence on redshift, optical luminosity, or hemisphere. For the radio-quiet population, the X-ray--UV relation has slope $0.61$ and effective intrinsic dispersion of $0.25$ dex. Radio-loud quasars are approximately three times stronger in X-rays at fixed UV luminosity.}
{The QUBRICS Collection provides a statistically powerful reference sample for the rare, luminous quasar population at $2.5<z \leq 5.0$. Its bright-end slope is consistent with recent complementary determinations and shows no measurable evolution, whereas the evolution of the normalization requires a more flexible description than a single power law in $1+z$. Radio loudness is associated with enhanced X-ray emission at fixed ultraviolet luminosity.}


   \maketitle
\nolinenumbers

\section{Introduction}
\label{sec:introduction}
Quasars (QSOs), the most luminous persistent sources in the Universe, are powerful tools for investigating a wide range of astrophysical and cosmological phenomena. Their extreme luminosities make them observable over vast cosmological distances and allow them to be used as bright background beacons. In particular, QSOs at $2.5<z \leq 5$ probe a crucial epoch that includes the peak and subsequent decline of supermassive black hole (SMBH) accretion activity \citep{Zhang2024}, the rapid assembly of massive galaxies \citep{Carnall2023}, and the evolution of the intergalactic medium (IGM) toward the end of H~{\sc i} reionization \citep{Bosman2022,Fan2023}. The most luminous QSOs in this redshift interval, although rare, are of exceptional scientific interest. Their high-resolution spectra enable detailed studies of the ionization state, chemical enrichment, and thermal evolution of the IGM \citep{McQuinn2016,Fan2023}. These objects also provide stringent constraints on models of black hole formation and growth, testing whether massive black hole seeds, sustained near-Eddington accretion, or episodes of super-Eddington accretion are required to explain the early appearance of the most massive SMBHs \citep{Zhang2024,Li2024}. The evolution of the QSO luminosity function provides a direct statistical constraint on these growth histories by tracing the active black hole population as a function of luminosity and cosmic epoch \citep{Richards2006, Hopkins2007, Schindler2019}.
Bright high-redshift QSOs are also prime targets for experiments in fundamental physics. Their absorption spectra can be used to test Big Bang nucleosynthesis through measurements of primordial elemental abundances, particularly deuterium \citep{CookePettini18Deuterium,Guarneri2024_Deuterium}, and to search for possible variations of fundamental constants \citep{Murphy2022}. Moreover, the long and densely populated Ly$\alpha$ forests in their spectra make the brightest QSOs uniquely valuable for experiments aimed at detecting the cosmological redshift drift \citep{Trost2025}. Such a measurement would provide a direct and largely model-independent probe of the evolution of the cosmic expansion rate. The QUBRICS survey (QUasars as BRIght beacons for Cosmology in the Southern hemisphere) was conceived to address the historical scarcity of bright high-redshift QSOs in the Southern sky \citep{Calderone2019}. The survey combines wide-field optical and infrared photometry with complementary machine-learning (ML) techniques to identify QSO candidates with high completeness and success rate \citep{Guarneri2021,Guarneri2022,Calderone2024}. A continuing program of spectroscopic follow-up \citep{Boutsia2020}, together with the exploitation of major spectroscopic data releases from Gaia DR3 \citep{GaiaSp2022} and DESI \citep{DESI_DRI2025}, has led to the identification of several thousand new QSOs and has substantially expanded the QUBRICS database \citep{Cristiani2023,Porru2026}. The QUBRICS selection was recently benchmarked against an independent sample of QSOs identified from Gaia DR3 spectra, yielding an overall spectroscopic completeness estimate of $82\%$ \citep{Porru2026}.

In this paper, we present the QUBRICS Collection of the most luminous QSOs at $2.5<z \leq 5.0$, a statistically controlled and multiwavelength data set designed to support a broad range of astrophysical and cosmological investigations. Homogeneous absolute magnitudes are derived from the available optical photometry, known strongly lensed systems are identified and treated separately, and the radio and X-ray properties of the Collection are characterized using RACS-mid, VLASS, and eROSITA data. A key application of a statistically controlled collection of very luminous QSOs is the measurement of the bright end of the QSO luminosity function. At $z>3$, the bright tail traces the space density of the most massive and rapidly accreting black holes and provides an important boundary condition for models of SMBH growth, AGN feedback, and the contribution of QSOs to the ultraviolet ionizing background. The QUBRICS Collection is particularly well suited to this purpose because it probes the rarest and most luminous QSOs over a very large sky area, while the completeness of the underlying selection has been independently assessed. We therefore use the QUBRICS Collection both as a reference catalog of bright high-redshift QSOs and as a statistical sample for an unbinned measurement of the bright-end QSO luminosity function over $2.5<z \leq 5.0$. Rather than deriving the primary luminosity-function constraints from binned $1/V_{\max}$ estimates, we fit the bright-end power-law parameters directly to the unbinned $(M_{1450},z)$ distribution using an inhomogeneous Poisson likelihood.
We then test for redshift evolution of the bright-end slope and use simulated catalogs to evaluate whether the adopted density-evolution model reproduces the observed magnitude and redshift distributions.
Finally, we place the luminosity-function results in the broader context of the lensing incidence and the radio and X-ray properties of the Collection.

Throughout this paper, we adopt a flat $\Lambda$CDM cosmology with
$H_0 = 67.4$\,km\,s$^{-1}$\,Mpc$^{-1}$, $\Omega_{\rm m} = 0.315$,
and $\Omega_\Lambda = 0.685$ \citep{Planck18}.
\section{The QUBRICS Collection}
\label{sec:collection}
A distinctive feature of QUBRICS is its dynamic training strategy. After each spectroscopic campaign or major release of QSO redshifts in the literature, the training sets are updated to incorporate the newly confirmed identifications.

This procedure results in a continuously evolving list of QSO candidates. The Collection analyzed in this paper is, however, a frozen catalog release, available at the CDS together with the adopted photometry, redshifts, and multiwavelength quantities. All results reported here refer exclusively to this fixed release. Reconstructing a time-dependent selection function for the complete QUBRICS candidate-generation process remains non-trivial.
This is further complicated by the fact that some of the photometric surveys used by QUBRICS, including SkyMapper \citep{Onken2024}, Pan-STARRS1 \citep{Chambers2016}, DES \citep{DES_DR2_2021}, and SDSS \citep{SDSS_DR17_2022}, do not provide full-sky coverage. Nevertheless, the substantial overlap among these datasets, together with the use of diverse and complementary selection techniques, provides a high level of completeness, particularly at the bright end of the magnitude distribution.
QUBRICS candidate selection employs two complementary ML algorithms: an eXtreme Gradient Boosting classifier \citep[XGB;][]{Calderone2024} and a probabilistic random forest
\citep[PRF;][]{Guarneri2022}. These are the same two strategies evaluated by \cite{Porru2026}, and the QUBRICS Collection analyzed here is drawn exclusively from their candidates.
The completeness of the QUBRICS survey was independently benchmarked by \citet{Porru2026} using spectroscopically confirmed QSOs identified from Gaia DR3 spectra. Throughout this work, we adopt their overall completeness estimate,
\begin{equation}
C_{\rm QU}=0.82.
\label{eq:qubrics_completeness}
\end{equation}
Since this completeness correction is assumed to be independent of luminosity within the range considered here, it affects the normalization of the luminosity function but not its inferred bright-end slope.

Three aspects of $C_{\rm QU}$ deserve comment. First, the Gaia DR3 reference
sample of \citet{Porru2026} and the QUBRICS input datasets share the same
astrometric criteria (proper-motion significance and
\texttt{parallax\_over\_error} below 3). QSOs failing these criteria are
missed by both, so that $C_{\rm QU}$ refers to ``astrometrically stationary''
QSOs; for Gaussian errors these criteria exclude $\approx1.4\%$ of genuine
QSOs, and $C_{\rm QU}$ may overestimate the absolute completeness by a few percent.
Second, \citet{Porru2026} distinguish two sources of incompleteness: the
dataset completeness, i.e., the fraction of QSOs present in the photometric
input catalogs ($97$--$98\%$, the losses being due to failed cross-matches or
missing photometry), which is not expected to depend on redshift; and the
recall of the classifiers, which is approximately constant with magnitude and
redshift, except for a lower value at $z<3$. Since their reference sample is
limited to $G<18.25$ and $z\lesssim3.8$, we tested the redshift dependence of
the recall over the full magnitude and redshift range with the confusion
matrices of the classifiers in 10 random 80/20 training/test partitions:
the recall remains constant at $\simeq 90\%$, within the uncertainties, in the three redshift intervals $2.5<z\leq3.0$, $3.0<z\leq4.0$, and $4.0<z\leq5.0$ (see Sect.~\ref{subsec:lf_slope_test}). This is
consistent with the slightly higher recall at $z>3$ ($\simeq90\%$) than at
$z>2.5$ ($\simeq85\%$) found by \citet{Calderone2024}. We therefore adopt a
redshift-independent $C_{\rm QU}$ and quantify the effect of a residual
dependence in Sect.~\ref{subsec:discLFUN}.
Third, \citet{Porru2026} found a completeness of $87\%$ for the XGB selection
in the Pan-STARRS1 footprint and of $64\%$ for the PRF selection in the
SkyMapper footprint. In the QUBRICS survey, however, XGB is applied to the
SkyMapper, DES, and Pan-STARRS1 datasets, whereas PRF is applied only to
SkyMapper, so that the southern sky is partially covered by both methods. The surface
density of the Collection is indeed uniform: $50.9\pm1.8$ and $49.7\pm3.4$
QSOs per $1000$~deg$^2$ at $\mathrm{DEC}>-30\degr$ and
$\mathrm{DEC}\leq-30\degr$, respectively, and the northern and southern
hemispheres differ by $3\pm6\%$. A completeness ratio of $0.64/0.87$ between
the two regions is excluded at $\approx3\sigma$, and we treat the Collection
as a single survey with one effective completeness.
\subsection{Definition of the sample} \label{subsec:sample_definition} We extracted a sample of highly luminous QSOs from the QUBRICS database by applying the following criteria:
\begin{itemize}
\item redshift $2.5 < z \leq 5.0$;
\item absolute magnitude $M_{1450} \leq -27.7$;
\item galactic latitude $|b|>30^\circ$.
\end{itemize}
The Galactic-latitude cut limits the analysis to regions with relatively low foreground extinction and reduced stellar contamination. The absolute-magnitude threshold restricts the sample to the bright end of the QSO luminosity function, which is the regime investigated in this work.
The threshold $M_{1450}=-27.7$ was adopted to define a uniformly very luminous sample lying well above the QSO luminosity-function knee throughout the redshift interval considered. It is an absolute-magnitude selection rather than a single apparent-magnitude limit: the corresponding observed magnitude depends on redshift, the available survey passband, and the adopted $K$-correction.

All objects in the Collection are spectroscopically confirmed QSOs.
The Collection is selected through luminous rest-frame ultraviolet emission and optical spectroscopic QSO classification and is therefore effectively a Type~1, unobscured-QSO sample. It is not designed to provide a complete census of obscured or Type~2 AGN. The luminosity function and the radio and X-ray fractions derived below should therefore be interpreted as referring to the optically selected Type~1 QSO population.
The adopted redshifts originate either from the dedicated QUBRICS spectroscopic campaigns or from spectra published in the literature and available through public archives. All source identifications and redshift measurements were reviewed individually and were further checked through the extraction and inspection of the available SPHEREx near-infrared spectra \citep{SPHEREx2026, SPHERExpipeline2026}. The typical uncertainty of the adopted redshifts is $\sigma_z \approx 0.005$,
estimated from the rms scatter between repeated spectroscopic measurements of
the same sources and from comparison with published redshifts for objects in
common with the literature.
A detailed description of the spectroscopic data, redshift assessment, and spectral properties of the Collection will be presented by Pallikkara et al. (in preparation).

The resulting QUBRICS parent catalog contains 1054 entries, representing 1053 distinct physical QSOs because the two images of the gravitationally lensed quasar
J2244$-$0550 are retained as separate catalog entries.
The complete catalog is presented in Appendix~\ref{appendix:main_catalog}, while the principal properties and distributions of the sample are discussed below.
\subsection{Absolute magnitudes at 1450~\AA}
\label{subsec:absolute_magnitudes}
The absolute magnitude at rest-frame 1450~\AA\ was calculated from the available optical photometry by assuming a power-law QSO continuum,
\begin{equation}
f_\nu \propto \nu^{\alpha_{\rm opt}}, \qquad \alpha_{\rm opt}=-0.7,
\label{eq:optical_spectral_index}
\end{equation}
following \citet{Cristiani2016}.
For an observed AB magnitude $m_{\rm obs}$, the absolute magnitude was computed as
\begin{align} M_{1450} ={}& m_{\rm obs} - A_\lambda - 5\log_{10}\left(\frac{D_L}{\mathrm{Mpc}}\right) - 25 + 2.5\log_{10}(1+z) \notag\\ &{} +2.5 ~\alpha_{\rm opt} \log_{10}\left[ \frac{1450(1+z)} {\lambda_{\rm rep}} \right],
\label{eq:Kcorr}
\end{align}
where \(D_L\) is the luminosity distance in Mpc, \(A_\lambda\) is the Galactic extinction in the selected passband, and \(\lambda_{\rm rep}\) is the representative wavelength of that passband, expressed in \AA. Galactic extinction was calculated using the reddening maps of \citet{GAlExt2011} and survey-dependent passband coefficients. The last term in Eq.~(\ref{eq:Kcorr}) accounts for the difference between the observed passband wavelength and the redshifted rest-frame wavelength of interest. It vanishes when
\begin{equation}
\lambda_{\rm rep}=1450(1+z)~\text{\AA}.
\end{equation}

\subsection{Survey-dependent passbands}
\label{subsec:filter_selection}
Filters denoted by the same letter do not have identical response curves in the different imaging surveys. We therefore adopted survey-dependent representative wavelengths, listed in Table~\ref{tab:filter_wavelengths}, both in the \(K\)-correction and when selecting the passband closest to redshifted 1450~\AA.
\begin{table}
\caption{Survey-dependent representative wavelengths adopted for the calculation of $M_{1450}$.}
\label{tab:filter_wavelengths}
\centering
\begin{tabular}{llc}
\hline\hline
Survey & Filter & $\lambda_{\rm rep}$ [\AA] \\
\hline
DES/DECam\tablefootmark{a}   & $r$          & 6420 \\
                             & $i$          & 7840 \\
                             & $z$          & 9260 \\
\noalign{\smallskip}
Pan-STARRS1\tablefootmark{b} & $r_{\rm P1}$ & 6170 \\
                             & $i_{\rm P1}$ & 7520 \\
                             & $z_{\rm P1}$ & 8660 \\
\noalign{\smallskip}
SDSS\tablefootmark{c}        & $r$          & 6166 \\
                             & $i$          & 7480 \\
                             & $z$          & 8932 \\
\noalign{\smallskip}
SkyMapper\tablefootmark{d}   & $r$          & 6170 \\
                             & $i$          & 7790 \\
                             & $z$          & 9160 \\
\noalign{\smallskip}
Gaia DR3\tablefootmark{e}    & $G$          & 6218 \\
                             & $G_{\rm RP}$ & 7769 \\
\hline
\end{tabular}
\tablefoot{Fixed wavelengths used both in the power-law $K$-correction and
to select the passband closest to rest-frame 1450~\AA.
\tablefoottext{a}{Central wavelengths, NOIRLab DECam filter documentation
(\url{https://noirlab.edu/science/programs/ctio/filters/Dark-Energy-Camera}).}
\tablefoottext{b}{Effective wavelengths \citep{Tonry2012,Chambers2016}.}
\tablefoottext{c}{Central wavelengths
(\url{https://www.sdss4.org/instruments/camera/}).}
\tablefoottext{d}{DR4 central wavelengths \citep{Onken2024}.}
\tablefoottext{e}{Pivot wavelengths from the SVO Filter Profile Service
(\url{https://svo2.cab.inta-csic.es/svo/theory/fps3/}); given the broad
passbands, they are indicative rather than source-specific.}
}
\end{table}
The sources and type of each wavelength are given in the notes to Table~\ref{tab:filter_wavelengths}.
Strictly speaking, the effective wavelength of a broad passband depends on the source spectral energy distribution. In a QSO, it may also vary with redshift as emission lines move through the passband. The use of one fixed representative wavelength per survey and filter is therefore an approximation consistent with the adopted power-law \(K\)-correction.

To quantify this approximation, we computed synthetic photometry of the QSO
SED model of \citet{Temple2021}, including luminosity-dependent emission lines
and Ly$\alpha$-forest absorption, through the DECam, Pan-STARRS1, SDSS, and
SkyMapper throughputs, at the redshift and in the passband adopted for each
QSO. Because the passbands include emission-line flux (mainly
\ion{Si}{iv}, \ion{C}{iv}, and Ly$\alpha$), Eq.~(\ref{eq:Kcorr}) yields $M_{1450}$ brighter
than the continuum value by 0.18~mag on average, with a redshift dependence
below 0.03~mag among the intervals of Sect.~\ref{subsec:lf_slope_test}. The size of the offset depends
on the emission-line strength, which varies from object to object and is not
known individually: for weak to strong lines it ranges from 0.13 to 0.30~mag at
$z>4$. We therefore retain the purely photometric definition of Eq.~(\ref{eq:Kcorr}), a
power-law $K$-correction commonly adopted for photometric samples
\citep[e.g.,][]{Cristiani2016}, and note that it raises the normalization by
$\simeq0.2$~dex with respect to continuum-based $M_{1450}$, while leaving the
bright-end slope and the redshift evolution essentially unaffected
($\lesssim0.03$~dex).
\subsection{Selection of the observed passband} \label{subsec:observed_band_choice} For every QSO, we selected the available optical passband whose representative wavelength was closest to the redshifted reference wavelength,
\begin{equation}
\lambda_{\rm target}=1450(1+z)~\text{\AA}.
\label{eq:target_wavelength}
\end{equation}
In practice, the procedure selects the $r$ band at the lower redshifts, the $i$ band over most of the intermediate-redshift range, and the $z$ band at the highest redshifts. The approximate $r$--$i$ crossover lies at $z\simeq3.7$--$3.9$, while the $i$--$z$ crossover lies at $z\simeq4.6$--$4.9$, depending on the survey passbands. Gaia $G$ is used only when no suitable ground-based measurement is available. The actual selection was performed object by object using the representative wavelengths and the photometric measurements available for each QSO.
 The selected passbands generally lie close to redshifted 1450~\AA, making the continuum-dependent term in Eq.~(\ref{eq:Kcorr}) relatively small, typically below 0.2 mag. This minimizes the sensitivity of \(M_{1450}\) to the assumed spectral index and limits the extrapolation across the QSO spectral energy distribution. When suitable photometric measurements were available from more than one survey, we adopted the following decreasing priority order:
\begin{equation}
{\rm DES} \;>\; {\rm Pan\mbox{-}STARRS1} \;>\; {\rm SDSS} \;>\; {\rm SkyMapper} \;>\; {\rm Gaia}.
\label{eq:photometric_priority}
\end{equation}
Gaia photometry was used only as the lowest-priority backup because the \(G\) and \(G_{\rm RP}\) passbands are substantially broader than the ground-based \(r\), \(i\), and \(z\) filters.

The statistical luminosity-function sample is defined in Sect.~\ref{sec:lensing_magnification} after consolidating duplicated lensed images, correcting known lenses for macro-magnification, and reapplying the luminosity threshold to $M_{1450}^{\rm int}$.

\section{Characterization of the QUBRICS Collection}
\label{sec:collection_characterization}

\begin{figure}
 \centering
 \includegraphics[width=\columnwidth]
 {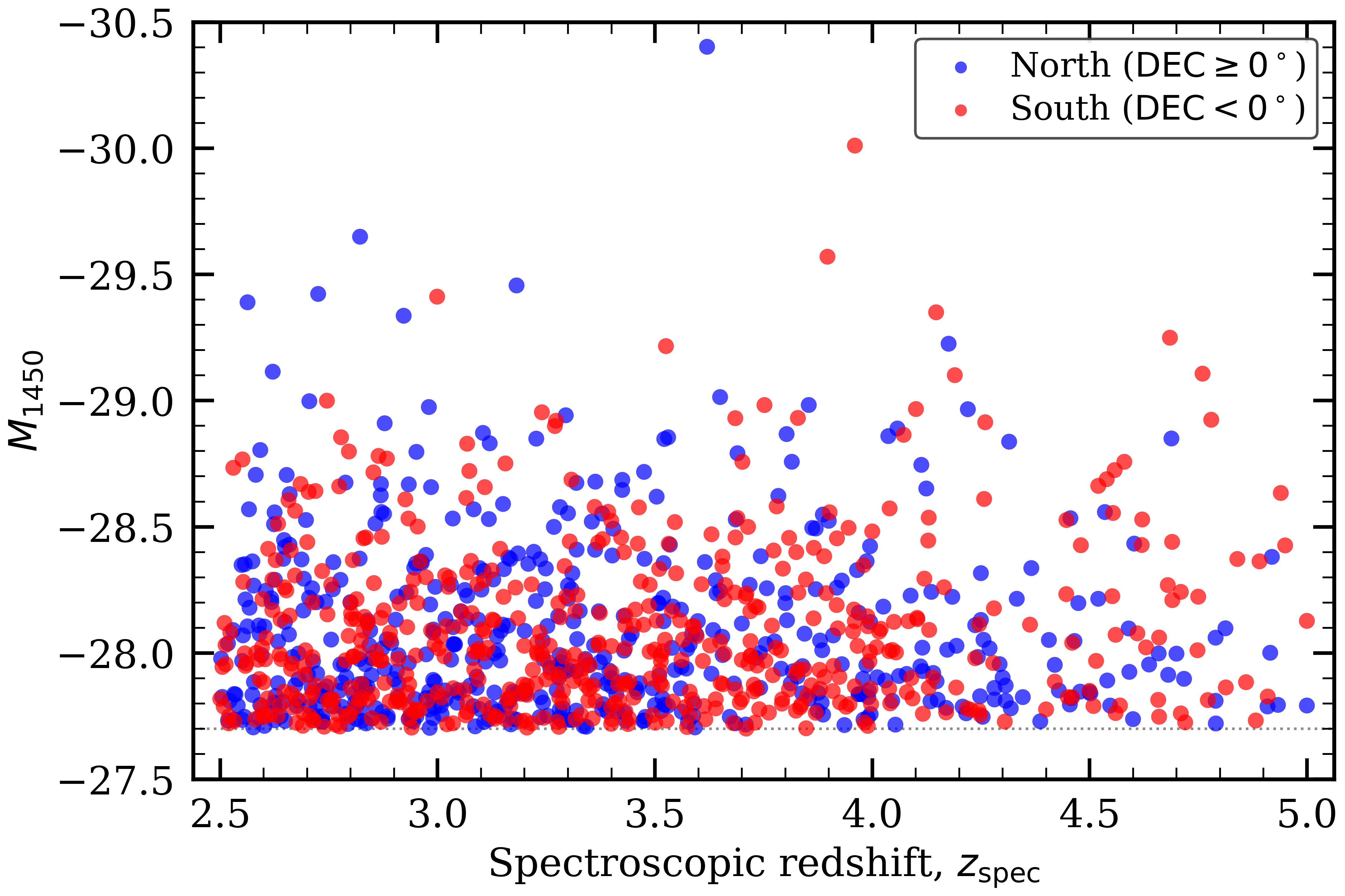}
 \caption{
 Distribution of the QSOs in the QUBRICS Collection in the
 $M_{1450}$--spectroscopic-redshift plane. More negative values of
 $M_{1450}$ correspond to higher ultraviolet luminosities. The
 horizontal dotted line marks the adopted absolute-magnitude
 threshold, $M_{1450}=-27.7$.
 }
 \label{fig:zspec_magabs}
\end{figure}

Figure~\ref{fig:zspec_magabs} shows the distribution of the QSOs in
the QUBRICS Collection in the $M_{1450}$--redshift plane. The
Collection covers the interval $2.5<z\leq5.0$ and is limited to
$M_{1450}\leq-27.7$. As expected for a luminosity-limited sample,
most objects are concentrated close to the adopted absolute-magnitude
threshold, although the Collection also includes a smaller number of
exceptionally luminous QSOs with $M_{1450}\lesssim-29$.

\begin{figure}
 \centering
 \includegraphics[width=\columnwidth]
 {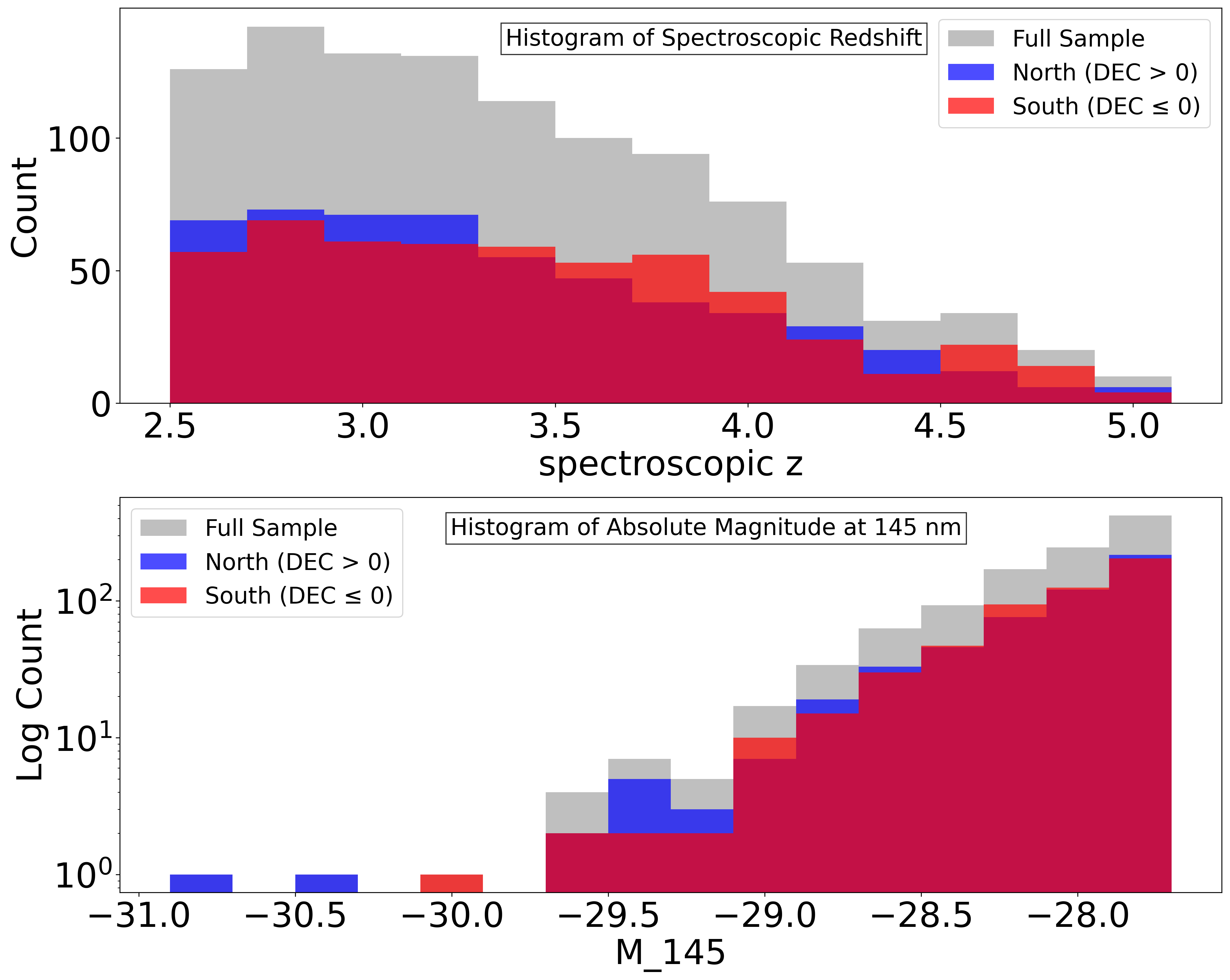}
 \caption{
 Redshift and $M_{1450}$ distributions of the QUBRICS Collection.
 The complete Collection is shown in gray, while the subsets at
 $\mathrm{DEC}\geq0^\circ$ and $\mathrm{DEC}<0^\circ$ are shown in
 blue and red, respectively.
 }
 \label{fig:histos_zspec_Mabs}
\end{figure}

Figure~\ref{fig:histos_zspec_Mabs} shows the corresponding redshift
and absolute-magnitude distributions. The complete Collection is
shown in gray, while the subsets at non-negative and negative
declinations are shown in blue and red, respectively.

Of the 1054 catalog entries,
520 are at $\mathrm{DEC}\geq0^\circ$ and 534 at
$\mathrm{DEC}<0^\circ$, corresponding to $49.3\%$ and $50.7\%$ of
the Collection, respectively. The sample is therefore almost equally
divided between the two celestial hemispheres.

\subsection{Correction for gravitational-lensing magnification}
\label{sec:lensing_magnification}

Some QSOs in the Collection are known to be strongly gravitationally
lensed and may therefore appear significantly more luminous than their
intrinsic luminosity. A search of the literature and existing
databases identified ten entries in the original catalog compilation
associated with known lensed QSOs. Two of these entries correspond to
the two images of J2244$-$0550 and represent a single background QSO.
After consolidating these two images, the Collection contains nine
distinct known strongly lensed systems, listed in
Table~\ref{tab:lensed_qsos}.

\begin{table*}
\centering
\caption{Known gravitationally lensed QSOs in the QUBRICS Collection.}
\label{tab:lensed_qsos}
\begin{tabular}{p{0.18\textwidth}rrccccp{0.22\textwidth}}
\hline\hline
NAME & RA & DEC & $z_{\rm QSO}$ & $z_{\rm lens}$ & Multiplicity & $\mu$ & References \\
\hline
J014516.60$-$094517.3 & 26.31915 & $-$9.75480 & 2.719 & 0.491 & Double & 2.6 & \citet{Surdej1987, Ducourant2026} \\
J080357.75$+$390823.1 & 120.99064 & 39.13974 & 2.974 & 1.0--1.5 & Quad & 10 & \citet{Liu2026, Ducourant2026} \\
J083141.71$+$524517.6 & 127.92380 & 52.75489 & 3.911 & $\sim$3? & Triple & 100 & \citet{Egami2000,Lewis2002, Ducourant2026} \\
J113440.58$-$210323.2 & 173.66910 & $-$21.05643 & 2.774 & 0.5--1.5 & Quad & 12 &  \citet{Lucey2018,Rusu2019, Ducourant2026}\\
J121057.03$+$095427.1 & 182.73764 & 9.90751 & 3.803 & -- & Double & 4 & \citet{Maoz1993} \\
J141546.28$+$112943.3 & 213.94282 & 11.49537 & 2.556 & $1.88^{+0.09}_{-0.11}$ & Quad & 11 & \citet{Magain1988,Goicoechea2010, Ducourant2026} \\
J142438.12$+$225600.9 & 216.15883 & 22.93358 & 3.620 & 0.339 & Quad & 12 & \citet{Patnaik1992,Hogg1994} \\
J144254.78$+$405535.5 & 220.72826 & 40.92654 & 2.589 & 0.284 & Double & 4.5 & \citet{Sergeyev2016,Shalyapin2019} \\
J224411.33$-$055049.5& 341.047213 & $-$5.847081 & 2.839 & -- & Double & 4 & \citet{Lemon2023} \\
J224411.37$-$055050.4& 341.047362 & $-$5.847323 \\
\hline
\end{tabular}
\tablefoot{For each system we report the QUBRICS name, coordinates, source and lens redshifts, image multiplicity, and the adopted total macro-magnification. The two entries of J2244$-$0550 in the input catalog correspond to the two images of the same lens system and are therefore combined into a single entry.}
\end{table*}

For each system, the intrinsic absolute magnitude was estimated as
\begin{equation}
 M_{1450}^{\rm int}
 =
 M_{1450}^{\rm obs}
 +
 2.5\log_{10}\mu,
 \label{eq:lensing_correction}
\end{equation}
where $\mu$ is the adopted total macro-magnification of the complete
multiple-image system. The positive correction in
Eq.~(\ref{eq:lensing_correction}) makes the de-lensed absolute
magnitude less negative, as expected for an intrinsically less
luminous source. Only one catalog entry per physical background QSO
was considered in the statistical analysis.
The
intrinsic, de-magnified value $M_{1450}^{\rm int}$ was used in all
analyses requiring the intrinsic ultraviolet luminosity, including the
luminosity-function determination.

Whenever possible, we adopted an object-specific magnification from
the literature. The most notable case is
J083141.71$+$524517.6, the lensed BAL QSO APM~08279$+$5255. We adopted
$\mu=100$, consistently with the lens model of \citet{Egami2000}, who
inferred a magnification of order 100 from the rest-frame ultraviolet
to the mid-infrared. \citet{Lewis2002} obtained a similarly large
continuum magnification, of order 90. The inferred magnification of
this system is model dependent and may vary with the size of the
emitting region. The adopted value should therefore be regarded as
appropriate for the compact optical/UV continuum and not necessarily
for the more extended far-infrared or molecular-gas components.

For systems without a reliable published macro-magnification, we
adopted approximate values based on the image multiplicity and
configuration. For double-image systems, we used the singular
isothermal sphere approximation as a simple reference model
\citep[e.g.,][]{Schneider1992,Kochanek2006}. In this model, a source
inside the Einstein radius produces two images with a total
magnification $\mu_{\rm tot}>2$, while the mean magnification over the
multiply imaged source plane is
$\langle\mu_{\rm tot}\rangle=4$. When an approximate image flux ratio
\begin{equation}
 R=\frac{F_{\rm bright}}{F_{\rm faint}}
\end{equation}
was available, we used the SIS relation
\begin{equation}
 \mu_{\rm tot}
 \simeq
 2\,\frac{R+1}{R-1}.
 \label{eq:sis_magnification}
\end{equation}
In the absence of a useful flux ratio, we adopted
$\mu_{\rm tot}=4$. The magnifications assigned to the double-image
systems are consequently typically in the range
$\mu_{\rm tot}\simeq3$--$5$.

Four-image systems require a non-circular lens potential, generally
described through an elliptical mass distribution, external shear,
or both. Their total magnifications are particularly sensitive to the
position of the source relative to the tangential caustic
\citep[e.g.,][]{Kochanek2006,Saha2024}. In the absence of a detailed
lens model, we adopted fiducial values
$\mu_{\rm tot}\simeq10$--$12$, guided where possible by the observed
image configuration and relative image brightnesses. These values are
working corrections for the luminosity-function analysis and should
not be interpreted as precise lens-model measurements.

The approximate magnifications carry substantial systematic
uncertainties resulting from the assumed lens mass profile, external
shear, source position, microlensing, and possible differential
magnification. We associate indicative uncertainties of approximately
$0.3$ dex with the adopted magnifications of double-image systems and
$0.4$--$0.5$ dex with those of four-image systems.

These uncertainties are not included in the formal statistical uncertainty assigned to each individual $M_{1450}^{\rm int}$ and should therefore be regarded as a systematic limitation of the de-lensed luminosities and of the derived luminosity function. Because only nine known systems are affected, we do not expect this uncertainty to dominate the global fit, but its effect should be quantified in future analyses with homogeneous lens models.

For J2244$-$0550, the total macro-magnification was applied once to the combined image flux,
\begin{equation}
 F_{\rm int}
 =
 \frac{F_{\rm A}+F_{\rm B}}{\mu_{\rm tot}}.
 \label{eq:j2244_flux}
\end{equation}
The two image entries were subsequently represented by a single QSO
in the statistical analysis.

We identify nine known strongly lensed QSO systems among the 1053 distinct physical QSOs represented in the parent catalog, corresponding to a raw lensing fraction
\begin{equation}
 f_{\rm lens}
 =
 \frac{9}{1053}
 =
 0.85\%.
 \label{eq:lens_fraction}
\end{equation}
This fraction should be regarded as a lower limit because the
identification is based on previously reported systems and no
dedicated, homogeneous search for lenses has yet been performed across
the complete QUBRICS Collection.

After removing the eight systems whose de-lensed magnitude $M^{\rm int}_{1450}$
is fainter than $-27.7$ (the ninth, J142438.12+225600.9, still satisfies the
cut), the bright-end luminosity-function analysis contains 1045 QSOs, of which
515 are at $\mathrm{DEC}\geq0\degr$ and 530 at $\mathrm{DEC}<0\degr$.

For comparison, the final statistical sample of the SDSS Quasar Lens
Search contains 26 lensed QSOs among 50\,836 spectroscopically
confirmed QSOs with $i<19.1$ and $0.6<z<2.2$, corresponding to a
fraction of approximately $0.05\%$ \citep{Inada2012}. This comparison
is not direct because QUBRICS probes substantially higher redshifts
and the bright tail of the QSO luminosity function, where both the
lensing optical depth and, particularly, the magnification bias are
expected to be larger. Magnification bias increases the observed
incidence of lenses in a flux-limited sample because intrinsically
fainter and more numerous QSOs can be magnified above the survey
threshold \citep[e.g.,][]{Turner1980,Kochanek2006}.

Calculations for high-redshift QSOs predict multiply imaged fractions
of approximately $0.4$--$0.8\%$ for ordinary high-redshift samples,
increasing to approximately $1$--$6\%$ for the brightest QSOs at
$z\simeq6$, depending on the adopted QSO luminosity function and the
velocity-dispersion function of the deflectors \citep{Yue2022}. The
observed QUBRICS fraction is therefore consistent with a percent-level
incidence of strong lensing among very luminous, high-redshift QSOs. A
homogeneous search based on high-angular-resolution imaging will be
required to establish the true lensing fraction and to identify
unresolved or small-separation systems.

\section{Bright-end luminosity-function estimate} \label{sec:lf_method}
\subsection{Unbinned likelihood} \label{subsec:lf_likelihood}
Since the present sample is designed to probe only the bright end of the QSO luminosity function, we do not attempt to fit a full double power-law model. In particular, we do not impose assumptions on the position of the so-called knee, \(M^\ast_{1450}\), or on the faint-end slope.
Instead, we model only the local bright tail sampled by QUBRICS.
This is justified because the knee lies at $M^*_{1450}\simeq-26.3$ at
$z\simeq4$ \citep{Boutsia2026}, more than a magnitude fainter than our
threshold.

In each redshift interval we write the differential luminosity function as
\begin{equation}
\log_{10}\Phi(M,z_j) = A_j + B_j(M-M_{\rm p}),
\label{eq:bright_tail_lf}
\end{equation}
where \(M\equiv M_{1450}\), \(A_j=\log_{10}\Phi(M_{\rm p},z_j)\), and \(B_j\) is the bright-end slope in magnitude space.

The choice of the pivot magnitude, $M_{\rm p}$, does not affect the inferred luminosity function, since it only corresponds to a re-parametrization of the same power-law model. It does, however, affect the covariance between the fitted normalization and slope.
In the parametrization of Eq.~(\ref{eq:bright_tail_lf}),
the parameter \(A_j\) is the value of the luminosity function at the pivot magnitude \(M_{\rm p}\). If \(M_{\rm p}\) is far from the magnitude range where the data provide most of the statistical weight, \(A_j\) becomes an extrapolated normalization and is strongly covariant with \(B_j\). This is the usual behavior of linear models with slope and intercept parameters: a change of pivot leaves the fitted relation unchanged, but redistributes the covariance between the intercept and the slope. Similar pivot choices are commonly used in statistical model fitting and cosmological parametrizations to define the point at which two correlated parameters are approximately decorrelated \citep{Hogg2010, Yang2019, Cortes2024}. Operationally, for an initial fit performed with an arbitrary pivot \(M_0\), the pivot that decorrelates the normalization and slope in a given redshift bin is
\begin{equation}
M_{{\rm p},j} = M_0 - \frac{{\rm Cov}(A_{0,j},B_j)} {{\rm Var}(B_j)} . \label{eq:decorrelating_pivot}
\end{equation}
We evaluated this quantity for the QUBRICS bright-end sample and found \(M_{{\rm p},j}\simeq -28.1\) in all three redshift intervals. We therefore adopt a common pivot \(M_{\rm p}=-28.1\). With this choice, \(A_j\) directly measures the LF normalization at \(M_{1450}=-28.1\), while the correlation between \(A_j\) and \(B_j\) is minimized. This makes the normalization evolution easier to interpret and avoids inflating the uncertainty on \(A_j\) through an unnecessary extrapolation.

The observed catalog is treated as a realization of an inhomogeneous Poisson point process. This is the natural statistical description when the data consist of individual objects drawn from an underlying continuous number-density field, rather than from pre-defined magnitude bins. In this case the luminosity function, after multiplication by the survey volume and completeness, defines the expected rate, or intensity, with which QSOs are observed as a function of absolute magnitude. This approach is closely related to the maximum-likelihood methods traditionally used to infer galaxy and quasar luminosity functions, such as the STY estimator and its extensions, in which the likelihood is constructed directly from the unbinned distribution of observed luminosities rather than from binned counts \citep{Marshall1983, Willmer1997, Kelly2008}.

For the adopted sky selection, the survey solid angle is
\begin{equation}
\Omega = 4\pi\left(1-\sin 30\degr\right) = 2\pi~{\rm sr}, \label{eq:survey_solid_angle}
\end{equation}
corresponding to the full sky outside the Galactic-latitude band $|b|\leq30\degr$. The comoving volume of redshift interval $j$ is therefore
\begin{equation}
V_j = \Omega \int_{z_{{\rm min},j}}^{z_{{\rm max},j}} \frac{dV}{dz\,d\Omega}\,dz. \label{eq:redshift_bin_volume}
\end{equation}
For a redshift bin \(j\) of comoving volume \(V_j\), and assuming that the QUBRICS completeness is described by a constant factor \(C_{\rm QU}\), the differential intensity in magnitude space is
\begin{equation}
\lambda_j(M)\,dM = C_{\rm QU}\, V_j\, \Phi(M,z_j)\,dM .
\end{equation}
The expected number of observed QSOs in that redshift bin, brighter than the limiting absolute magnitude \(M_{\rm lim}=-27.7\), is therefore
\begin{equation}
N_{{\rm exp},j} = C_{\rm QU}\, V_j \int_{-\infty}^{M_{\rm lim}} \Phi(M,z_j)\,dM . \end{equation}
Under this assumption, $C_{\rm QU}$ rescales the LF normalization but does not change the inferred magnitude dependence. Any residual dependence of the completeness on luminosity or redshift would, however, introduce an additional systematic uncertainty in the bright-end slope or in its inferred normalization evolution.
For the bright-end power-law parametrization adopted here,
\begin{equation}
\Phi(M,z_j) = 10^{A_j} 10^{B_j(M-M_{\rm p})},
\end{equation}
the integral is analytic:
\begin{equation}
N_{{\rm exp},j} = C_{\rm QU}\, V_j\, 10^{A_j} \frac{10^{B_j(M_{\rm lim}-M_{\rm p})}} {B_j\ln 10}, \qquad B_j>0 .
\label{eq:Nexp}
\end{equation}
The corresponding log-likelihood is then
\begin{equation}
\ln{\cal L}_j = \sum_{i=1}^{N_j} \ln \lambda_j(M_i) - N_{{\rm exp},j}. \label{eq:poisson_likelihood_bright_lf}
\end{equation}
The first term evaluates the model intensity at the magnitudes of the observed QSOs. The second term is the integral of the model intensity over the accessible magnitude range, and therefore gives the number of QSOs expected by the model in the survey volume. Together, the two terms ensure that the likelihood accounts both for the distribution of the observed magnitudes and for the total number of objects predicted by the luminosity function.
This formulation uses the full information contained in the unbinned magnitudes and avoids the arbitrary choice of magnitude-bin edges. Binned or cumulative luminosity functions are therefore used only for visualization and comparison with previous work, not as the primary estimator.

The slope \(B\) is related to the conventional bright-end slope \(\beta\) of a double power-law luminosity function through
\begin{equation}
B=-0.4(\beta+1), \qquad \beta=-\frac{B}{0.4}-1 .
\end{equation}

\subsection{Testing for redshift evolution of the bright-end slope} \label{subsec:lf_slope_test}
We first fit the three redshift intervals $2.5<z\leq3.0$, $3.0<z\leq4.0$, and $4.0<z\leq5.0$ independently, allowing both $A_j$ and $B_j$ to vary. Within each interval, the luminosity function is represented by Eq.~(\ref{eq:bright_tail_lf}) with one normalization $A_j$ and one slope $B_j$; the redshift dependence in this binned analysis is therefore represented by the variation of these parameters among the three intervals.
For fixed \(B\), the maximum-likelihood normalization in each bin is analytic:
\begin{equation}
10^{A_j} = \frac{N_j} {C_{\rm QU}\,V_j\,I(B)},
\end{equation}
where $I(B)$ is the magnitude integral already entering the expected number
in Eq.~(\ref{eq:Nexp}),
\begin{equation}
I(B) = \int_{-\infty}^{M_{\rm lim}} 10^{B(M-M_{\rm p})}\,dM = \frac{10^{B(M_{\rm lim}-M_{\rm p})}} {B\ln 10}, \qquad B>0.
\end{equation}
We compared the free-slope and common-slope models using the likelihood-ratio statistic
\begin{equation}
\Delta(2{\rm NLL}) = 2\left( {\rm NLL}_{\rm common} - {\rm NLL}_{\rm free} \right) = -2\ln\left( \frac{{\cal L}_{\rm common}} {{\cal L}_{\rm free}} \right), \label{eq:lf_likelihood_ratio}
\end{equation}
where ${\rm NLL}=-\ln{\cal L}$. Under the regularity conditions of Wilks' theorem, this statistic is asymptotically distributed as a $\chi^2$ variable, with a number of degrees of freedom equal to the difference in the number of free parameters between the two models \citep{Wilks1938}. The free-slope model contains three independent slopes, compared with one in the common-slope model, and therefore introduces two additional parameters. This comparison provides a direct test of whether the data require an evolution of the bright-end slope, without relying on binned LF estimates.

\subsection{Global density-evolution model} \label{subsec:lf_global_evolution}
Finally, we fit the full \(2.5<z \leq 5.0\) sample simultaneously with a separable model in magnitude and redshift,
\begin{equation}
\Phi(M,z) = 10^{A_0} \left(\frac{1+z}{4.5}\right)^\gamma 10^{B(M-M_{\rm p})}, \label{eq:global_evolution_model}
\end{equation}
where \(B\) is fixed to the common bright-end slope $B = 1.135$ measured from the data. With this choice of redshift normalization, \(A_0\) corresponds to the LF normalization at \(z=3.5\) and \(M_{1450}=M_{\rm p}\). The expected number of QSOs is \begin{equation} N_{\rm exp} = C_{\rm QU}\, \Omega\, 10^{A_0}\, I(B) \int_{z_{\rm min}}^{z_{\rm max}} \frac{dV}{dz\,d\Omega} \left(\frac{1+z}{4.5}\right)^\gamma dz , \end{equation} where \(\Omega=2\pi\) sr is the adopted survey solid angle. The corresponding unbinned likelihood includes both the absolute magnitudes and the redshifts of all QSOs in the sample.

To assess the adequacy of Eq.~(\ref{eq:global_evolution_model}), we performed a parametric simulation-based predictive check using $N_{\rm mock}=5000$ mock catalogs.
The check was conditioned on the observed catalog size, so that each mock catalog contains $N_{\rm QSO}=1045$ objects.
It therefore tests the predicted shapes of the $M_{1450}$ and redshift distributions, rather than the Poisson fluctuation in the total number of QSOs.
For each realization $k$, the parameters $\boldsymbol{\theta}_k=(A_{0,k},\gamma_k)$ were drawn from the multivariate Gaussian approximation defined by the maximum-likelihood estimates and their covariance matrix. The bright-end slope was kept fixed at the common-slope value $B_{\rm all}=1.135$. Since the mock catalog size is fixed, $A_{0,k}$ does not affect the normalized distributions from which the mock objects are drawn; the simulated redshift distribution depends on the realization through $\gamma_k$. The separable model in Eq.~(\ref{eq:global_evolution_model}) implies the normalized magnitude distribution
\begin{equation}
p(M\mid B_{\rm all}) = B_{\rm all}\ln 10\, 10^{B_{\rm all}(M-M_{\rm lim})}, \qquad -\infty<M\leq M_{\rm lim},
\label{eq:mock_m_pdf}
\end{equation}
where $M_{\rm lim}=-27.7$. Its cumulative distribution is
\begin{equation} F_M(M\mid B_{\rm all}) = 10^{B_{\rm all}(M-M_{\rm lim})}. \label{eq:mock_m_cdf}
\end{equation}
Mock absolute magnitudes were therefore generated by sampling its inverse,
\begin{equation} M = M_{\rm lim} + \frac{\log_{10}u}{B_{\rm all}}, \qquad u\sim{\cal U}(0,1).
\label{eq:mock_m_sampling}
\end{equation}
For each value of $\gamma_k$, mock redshifts were drawn from
\begin{equation}
p(z\mid\gamma_k) = \frac{ \dfrac{dV}{dz\,d\Omega} \left(\dfrac{1+z}{4.5}\right)^{\gamma_k} }{ \displaystyle \int_{z_{\rm min}}^{z_{\rm max}} \dfrac{dV}{dz'\,d\Omega} \left(\dfrac{1+z'}{4.5}\right)^{\gamma_k} dz' },
\label{eq:mock_z_pdf}
\end{equation}
over $z_{\rm min}<z\leq z_{\rm max}$, with $z_{\rm min}=2.5$ and $z_{\rm max}=5.0$. The corresponding cumulative distribution was evaluated numerically on a grid of 5000 redshift values, and mock redshifts were generated by inverse interpolation. Because the model is separable in magnitude and redshift, $M_{1450}$ and $z$ were drawn independently. For both the observed and simulated catalogs, the magnitudes and redshifts were transformed through their corresponding cumulative distributions. Under the fitted model, these transformed values should be uniformly distributed between zero and one. Their departure from uniformity was quantified using the one-sample Cram\'er--von Mises statistic,
\begin{equation} W_x^2 = \frac{1}{12N} + \sum_{i=1}^{N} \left[ F_x\left(x_{(i)}\right) - \frac{2i-1}{2N} \right]^2,
\label{eq:cvm_definition}
\end{equation}
where $x_{(i)}$ are the ordered values of either $M_{1450}$ or $z$.
We calculated separate discrepancies, $W_M^2$ and $W_z^2$, and defined the combined statistic
\begin{equation} T=W_M^2+W_z^2.
\label{eq:combined_discrepancy}
\end{equation}
Larger values of $T$ indicate poorer agreement with the model. For every parameter realization, both the simulated catalog and the observed catalog were evaluated using the same value of $\gamma_k$. This gives a simulated discrepancy $T_{{\rm mock},k}$ and a corresponding observed discrepancy $T_{{\rm obs},k}$. The predictive probability was estimated as
\begin{equation}
p_{\rm pred} = \frac{1}{N_{\rm mock}} \sum_{k=1}^{N_{\rm mock}} {\mathbb{I}} \left( T_{{\rm mock},k}\geq T_{{\rm obs},k} \right), \label{eq:predictive_probability}
\end{equation}
where ${\mathbb{I}}$ is the indicator function, which equals one when $T_{{\rm mock},k}\geq T_{{\rm obs},k}$ and zero otherwise. A small value of $p_{\rm pred}$ indicates that the observed catalog is more discrepant from the fitted model than nearly all catalogs generated by that model. As additional diagnostics, we also calculated separate Cram\'er--von Mises and Kolmogorov--Smirnov statistics for the magnitude and redshift distributions. The observed values of these marginal statistics were evaluated at the best-fit parameters and compared with their distributions in the mock catalogs. The predictive check tests the unbinned marginal distributions in $M_{1450}$ and $z$. It is not a fully two-dimensional goodness-of-fit test and, because the mock catalog size is fixed, it does not test the Poisson fluctuation in the total source count. Moreover, the check does not test for evolution of the bright-end slope, since $B=B_{\rm all}$ is fixed. Slope evolution has been tested separately through the free-slope versus common-slope likelihood-ratio comparison in Sect.~\ref{subsec:lf_slope_test}.

Because the luminosity function is modeled as a single power law over the fitted bright range, a horizontal luminosity shift is exactly degenerate with a change in normalization. The present data therefore constrain the evolution of the bright-tail amplitude, but do not by themselves distinguish pure density evolution from pure luminosity evolution within this restricted luminosity range.

\subsection{Bright-end slope}
\label{subsec:lf_results_slope}

The common-slope fit gives
\begin{equation}
 B_{\rm all}=1.135\pm0.035,
\end{equation}
corresponding to
\begin{equation}
 \beta=-3.84\pm0.09.
\end{equation}
The independent redshift-bin fits yield slopes consistent with this
value. Specifically, the best-fit values are
\begin{equation}
 B=1.166\pm0.064,\quad
 1.151\pm0.050,\quad
 1.034\pm0.079
\end{equation}
for $2.5 < z \leq 3.0$, $3.0 < z \leq 4.0$, and
$4.0 < z \leq 5.0$, respectively.

The contributions of the three redshift intervals to the
likelihood-ratio statistic are 0.247, 0.114, and 1.528,
respectively. Their sum gives
\begin{equation}
 \Delta(2{\rm NLL})_{\rm total}=1.89.
\end{equation}
The free-slope model introduces two additional parameters relative to
the common-slope model. Under the asymptotic $\chi^2$ approximation
described in Sect.~\ref{subsec:lf_slope_test}, the observed
likelihood-ratio statistic corresponds to
\begin{equation}
 p_{\rm LRT}\simeq0.39.
\end{equation}
The data therefore provide no significant evidence for evolution
of the bright-end slope over $2.5<z\leq5.0$.

The adopted pivot $M_{\rm p}=-28.1$ is close to the decorrelating
pivot in all redshift bins. The fitted correlations between $A$ and
$B$ are $-0.074$, $-0.060$, and $+0.047$,
for the $2.5 < z \leq 3.0$, $3.0 < z \leq 4.0$, and $4.0 < z \leq 5.0$ bins, respectively,
and the corresponding
decorrelating pivots are $-28.072$, $-28.077$, and $-28.120$.
Thus, the LF normalization at $M_{1450}=-28.1$ is measured with
negligible covariance with the bright-end slope.

\subsection{Evolution of the normalization}
\label{subsec:lf_results_norm}

With the slope fixed to the common value, the LF normalizations at
$M_{\rm p}=-28.1$ are
\begin{equation}
 \log_{10}\Phi
 =
 -8.546\pm0.024,\quad
 -8.616\pm0.019,\quad
 -9.066\pm0.033
\end{equation}
for the three redshift bins. In linear units, these correspond to
\begin{equation}
 \Phi(M_{\rm p})
 =
 2.84\times10^{-9},\quad
 2.42\times10^{-9},\quad
 8.60\times10^{-10}\,
 {\rm Mpc}^{-3}\,{\rm mag}^{-1}.
\end{equation}

\begin{figure}
 \centering
 \includegraphics[width=\columnwidth, trim=15 50 0 0, clip]
 {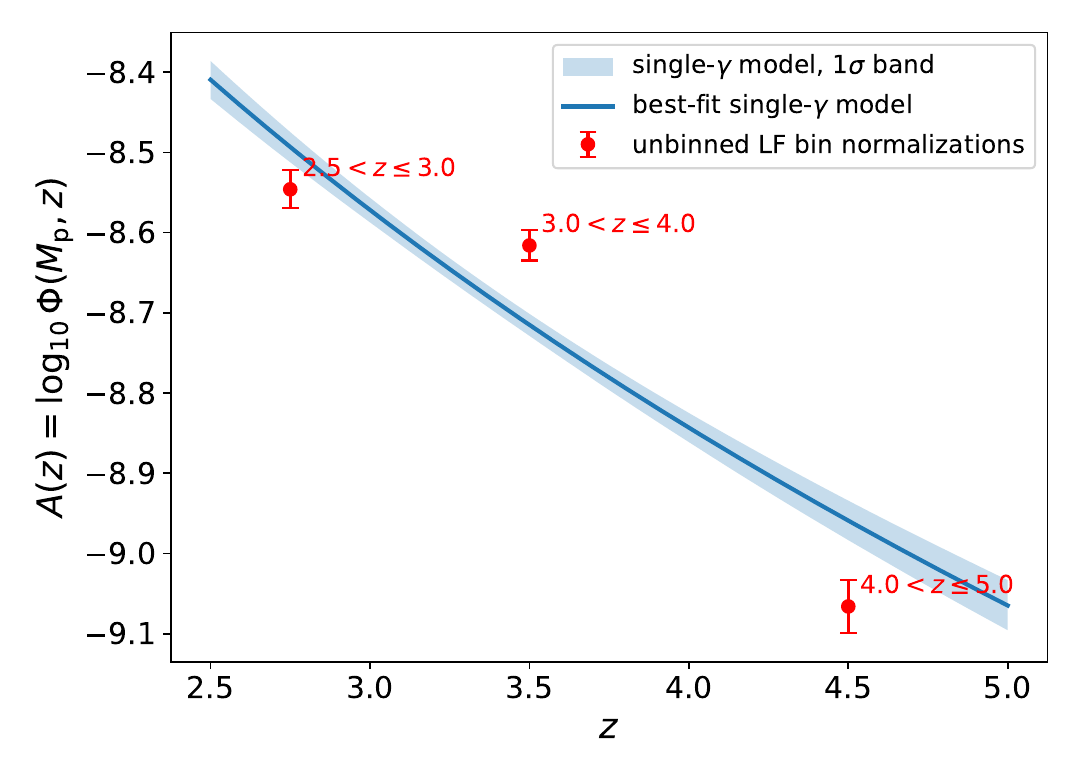}
 \caption{
 Evolution of the bright-end LF normalization at
 $M_{\rm p}=-28.1$. Orange points show the unbinned LF
 normalizations in the three redshift bins for a fixed common slope
 $B=1.135$. The blue curve and shaded region show the best-fit
 single-$\gamma$ model,
 $A(z)=A_0+\gamma\log_{10}[(1+z)/4.5]$, and its $1\sigma$
 uncertainty. The data show a mild decline up to $z\simeq3.5$,
 followed by a sharper decrease toward $z\simeq4.5$, suggesting a departure from the adopted single-$\gamma$ evolution.
 }
 \label{fig:norm_evolution}
\end{figure}

Figure~\ref{fig:norm_evolution} illustrates the redshift evolution of
the LF normalization at $M_{\rm p}=-28.1$. The independent
fixed-slope normalizations show only a mild decline from
$z\simeq2.75$ to $z\simeq3.5$, followed by a much stronger decrease
toward $z\simeq4.5$. The best-fit single-$\gamma$ model captures the
mean trend but not the detailed redshift dependence: the
$3.0 < z \leq 4.0$ point lies above the smooth model, while the
$4.0 < z \leq 5.0$ point lies below it.

The global density-evolution model of
Eq.~(\ref{eq:global_evolution_model}) gives
\begin{equation}
 A_0=-8.715\pm0.014,
 \qquad
 \gamma=-2.80\pm0.21,
\end{equation}
with $B$ fixed to the common bright-end slope $B=1.135$, measured from the data (Sect.~\ref{subsec:lf_results_slope}). The normalization is
defined at $M_{1450}=-28.1$ and $z=3.5$ and corresponds to
\begin{equation}
 \Phi(M_{1450}=-28.1,z=3.5)
 =
 (1.93\pm0.06)\times10^{-9}\,
 {\rm Mpc}^{-3}\,{\rm mag}^{-1}.
\end{equation}
The negative value of $\gamma$ confirms a significant decline in the
space density of luminous QSOs with redshift.

However, the simulation-based predictive check rejects this simple
single-$\gamma$ evolution. The observed combined discrepancy is
$T_{\rm obs}=1.76$, and none of the 5000 mock catalogs is at least
as discrepant. We therefore quote
$p_{\rm pred}<2\times10^{-4}$, corresponding to the resolution of the
Monte Carlo experiment. The rejection is driven primarily by the
redshift distribution, for which the predictive probabilities are
$p_{\rm CvM,z}=2\times10^{-4}$ and
$p_{\rm KS,z}=0.0036$. The magnitude distribution shows only mild
tension, with $p_{\rm CvM,M}=0.0376$ and
$p_{\rm KS,M}=0.067$.

Thus, while the bright-end slope is adequately described by a single power law, the evolution of the bright population is more complex than the specific single power law in $1+z$ adopted here.

\begin{table*}
\centering
\caption{Unbinned bright-end luminosity-function fits in the three redshift bins.}
\label{tab:bright_lf_fits}

\begin{tabular}{lccccccc}
\hline\hline
Redshift bin &
$N$ &
$A_{\rm free}$ &
$B_{\rm free}$ &
$\beta_{\rm free}$ &
corr$(A,B)$ &
$A_{\rm fixedB}$ &
Contribution to $\Delta(2{\rm NLL})$ \\
\hline
$2.5< z \leq 3.0$ &
333 &
$-8.547\pm0.024$ &
$1.166\pm0.064$ &
$-3.91\pm0.16$ &
$-0.074$ &
$-8.546\pm0.024$ &
0.247 \\

$3.0< z \leq 4.0$ &
539 &
$-8.616\pm0.019$ &
$1.151\pm0.050$ &
$-3.88\pm0.12$ &
$-0.060$ &
$-8.616\pm0.019$ &
0.114 \\

$4.0< z\leq5.0$ &
173 &
$-9.066\pm0.033$ &
$1.034\pm0.079$ &
$-3.59\pm0.20$ &
$+0.047$ &
$-9.066\pm0.033$ &
1.528 \\
\hline
\end{tabular}

\tablefoot{
The free-slope fit allows both $A$ and $B$ to vary
independently in each bin, whereas $A_{\rm fixedB}$ is obtained by
fixing the slope to the global value $B_{\rm all}=1.135$. The final
column gives the contribution of each redshift interval to the joint
likelihood-ratio statistic,
$2({\rm NLL}_{\rm common}-{\rm NLL}_{\rm free})$.
The normalization $A$ is defined as
$\log_{10}\Phi(M_{\rm p})$, with $M_{\rm p}=-28.1$ and $\Phi$ in
units of ${\rm Mpc}^{-3}\,{\rm mag}^{-1}$. The slope $B$ is defined
through $\log_{10}\Phi=A+B(M_{1450}-M_{\rm p})$ and is related to
the usual bright-end slope by $\beta=-B/0.4-1$. The three
contributions in the final column sum to
$\Delta(2{\rm NLL})=1.89$, corresponding to
$p_{\rm LRT}\simeq0.39$ for two additional parameters.
}
\end{table*}

\begin{table*}
\centering
\caption{Global bright-end LF evolution fit and simulation-based predictive check.}
\label{tab:global_evolution_ppc}

\begin{tabular}{ccccccccc}
\hline\hline
$B_{\rm fixed}$ &
$\beta_{\rm fixed}$ &
$A_0$ &
$\gamma$ &
corr$(A_0,\gamma)$ &
$T_{\rm obs}$ &
$p_{\rm pred}$ &
$p_{\rm CvM,M}$ &
$p_{\rm CvM,z}$ \\
\hline
$1.135\pm0.035$ &
$-3.84\pm0.09$ &
$-8.715\pm0.014$ &
$-2.80\pm0.21$ &
0.219 &
1.76 &
$<2\times10^{-4}$ &
0.0376 &
0.0002 \\
\hline
\end{tabular}

\tablefoot{
The model is
$\Phi(M,z)=10^{A_0}[(1+z)/4.5]^\gamma
10^{B(M-M_{\rm p})}$, with $M_{\rm p}=-28.1$ and $B$ fixed to the
global bright-end slope. The predictive probability $p_{\rm pred}$
is computed from the combined Cram\'er--von Mises discrepancy
$T=W_M^2+W_z^2$.
The normalization $A_0$ is defined at $M_{\rm p}=-28.1$ and
$z=3.5$, since the redshift evolution is normalized by
$(1+z)/4.5$. The fitted logarithmic normalization corresponds to
$\Phi=(1.93\pm0.06)\times10^{-9}\,
{\rm Mpc}^{-3}\,{\rm mag}^{-1}$. The small value of $p_{\rm pred}$
indicates that the single-$\gamma$ model is rejected, with the
discrepancy driven primarily by the redshift distribution. The
predictive check was conditioned on the observed catalog size, so
all mock catalogs contain the same number of objects as the observed
sample.
}
\end{table*}
\begin{figure}
 \centering
\includegraphics[width=\columnwidth, trim=30 50 0 10, clip]
 {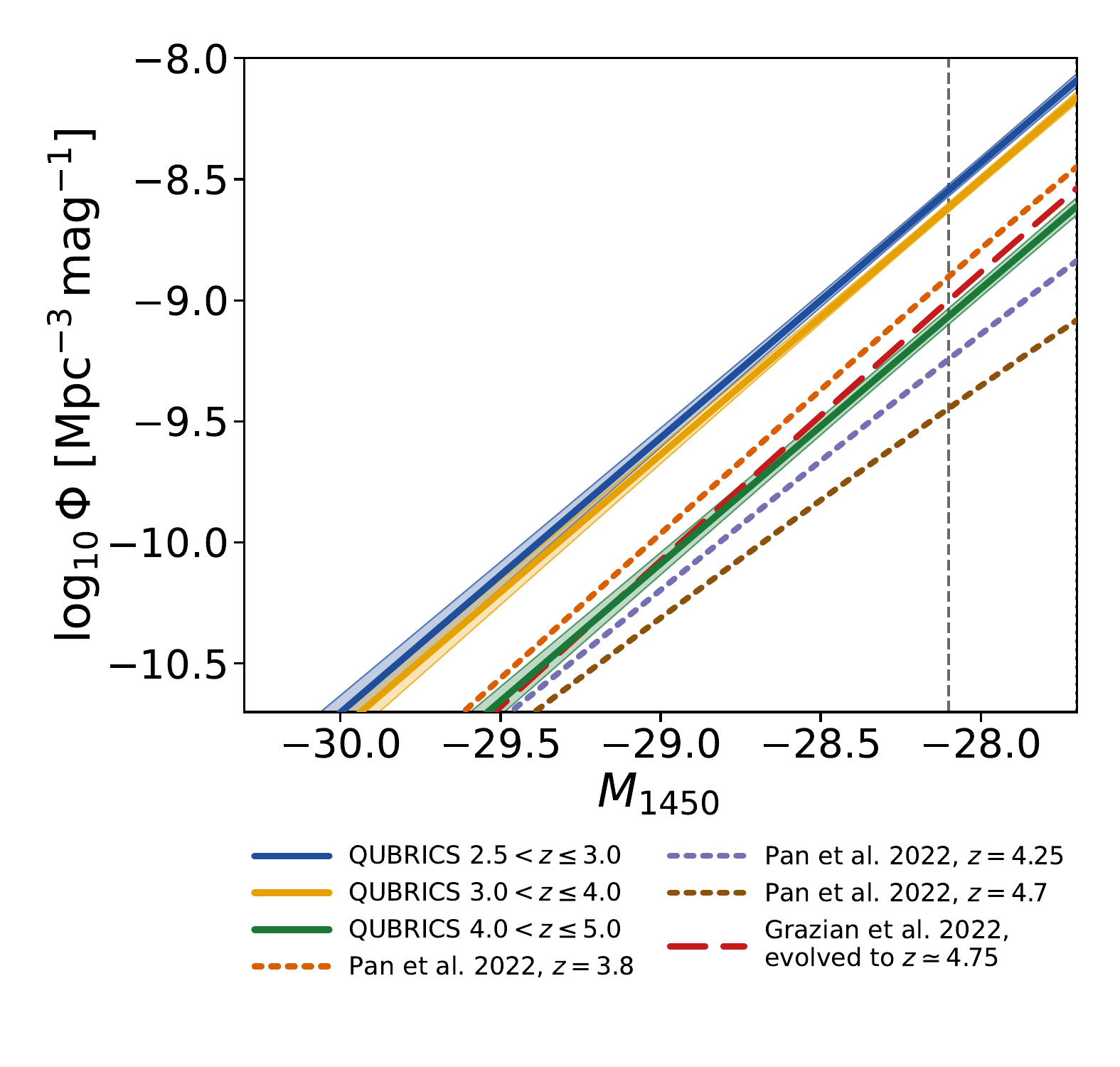}
 \caption{Bright-end QSO luminosity function from QUBRICS compared with recent literature determinations. Solid colored lines show the QUBRICS unbinned LF estimates in three redshift bins, obtained with a common bright-end slope $B=1.135$ ($\beta=-3.84$) and independent normalizations. Shaded regions show the corresponding $1\sigma$ uncertainties.
 Dotted curves show the double-power-law ``Best fit O+S+L'' models of \citet{Pan2022} at $z=3.8$, 4.25, and 4.7; note that \citet{Pan2022} is a multi-survey compilation combining their own overlap-region and Stripe 82 photometry with previously published QLF data, not an independent single-survey determination.
The dashed red curve is the \citet{Boutsia2021} QLF, itself based on QUBRICS
data, evolved to $z\approx4.75$ by \citet{Grazian2022}; it is therefore not an
independent constraint at that redshift.
 The gray vertical line marks the pivot $M_{\rm p}=-28.1$. Only the fitted bright-end region, $M_{1450}\leq -27.7$, is shown.}
 \label{fig:LF_comparison}
\end{figure}

\section{Radio and X-ray properties of the QUBRICS Collection} \label{sec:multiwavelength}
\subsection{Radio data}
\label{sec:radio_loudness}
We cross-matched the optical positions of the Collection QSOs with the RACS-mid1 DR2 and CIRADA VLASS Epoch 1 Quick Look radio catalogs using a matching radius of $5\arcsec$ \citep{Duchesne2024,Gordon2021}. RACS-mid1 DR2 provides integrated flux densities at an effective observing frequency of $1.3675$~GHz and covers the sample southward of approximately $\mathrm{DEC}=+40\degr$, whereas the VLASS Epoch 1 Quick Look catalog provides measurements at approximately $3$~GHz northward of $\mathrm{DEC}=-40\degr$.

The RACS and VLASS catalogs provide radio information for 897 and 887 QSOs,
respectively, 739 of which are covered by both surveys; their union comprises
all 1045 QSOs, 158 with RACS data only and 148 with VLASS data only. We adopted
integrated flux densities for catalog detections and local $5\sigma$ upper
limits otherwise. RACS detects 122 QSOs and VLASS 84; 67 are detected by both
surveys and 139 by at least one.

\subsection{Radio-loudness calculation}
\label{sec:RadioLoud}
We assumed power-law radio and optical continua, $S_\nu\propto\nu^{\alpha_{\rm r}}$ and $L_\nu\propto\nu^{\alpha_{\rm opt}}$, with $\alpha_{\rm r}=-0.5$ \citep[e.g.,][]{Jiang2007} and $\alpha_{\rm opt}=-0.7$ \citep{Cristiani2016}. For a radio flux density $S_{\nu_{\rm obs}}$ measured at the survey frequency $\nu_{\rm obs}$, the rest-frame 5-GHz monochromatic luminosity was calculated as \begin{equation} L_\nu(5\,\mathrm{GHz}) = \frac{4\pi D_{\rm L}^{2}}{1+z}\, S_{\nu_{\rm obs}} \left[\frac{5\,\mathrm{GHz}} {(1+z)\nu_{\rm obs}}\right]^{\alpha_{\rm r}}, \label{eq:l5_radio} \end{equation} where $D_{\rm L}$ is the luminosity distance. The 1450-\AA{} luminosity was derived from the absolute AB magnitude $M_{1450}$, and extrapolated to 4400 and 2500~\AA{} as \begin{equation} L_\nu(\lambda) = L_\nu(1450\,\text{\AA}) \left(\frac{1450}{\lambda}\right)^{\alpha_{\rm opt}}. \label{eq:optical_extrapolation} \end{equation} We then defined \begin{equation} R_{4400} = \frac{L_\nu(5\,\mathrm{GHz})}{L_\nu(4400\,\text{\AA})}, \qquad R_{2500} = \frac{L_\nu(5\,\mathrm{GHz})}{L_\nu(2500\,\text{\AA})}. \label{eq:radio_loudness} \end{equation} For radio non-detections, these quantities are upper limits. We classified a QSO as radio loud when $R_{4400}>10$. With the adopted optical slope, this is equivalent to $R_{2500}>14.85$, since $R_{2500}=1.485\,R_{4400}$. The two definitions consequently identify exactly the same radio-loud objects in our sample. We use $R_{4400}$ as the reference quantity below, while retaining $R_{2500}$ in the released catalog.

The RACS and VLASS classifications agree for 730 of the 739 QSOs covered by
both surveys ($98.8\%$). For the nine discordant objects we adopt VLASS at
$\mathrm{DEC}\geq0\degr$ and RACS at $\mathrm{DEC}<0\degr$; outside the common
region the available survey is used. The same hemispheric preference selects a
unique $R_{4400}$ value and upper-limit status in the overlap region, yielding
129 detections and 916 upper limits: ten objects detected in only one survey
have an upper limit in the preferred survey. The few discordances may arise
from the different frequencies, sensitivities, angular resolutions, and epochs
of the two surveys.
The radio-loud QSOs are distributed throughout the $2.5<z \leq 5.0$ interval, with no evident concentration in a narrow redshift range.
For the 67 QSOs detected by both surveys we measured
$\alpha_{\rm r}=\log(S_{\rm VLASS}/S_{\rm RACS})/\log(3/1.3675)$. The median is
$\alpha_{\rm r}=-0.15\pm0.12$ (bootstrap), with a scatter
$\sigma_{\rm NMAD}=0.69$ among individual objects.
The 53 radio-loud QSOs within this dual-detection subsample have a median $\alpha_{\rm r}=-0.21$. This result is comparable to the median $\alpha=-0.29^{+0.10}_{-0.09}$ measured by \citet{Gloudemans2021} between 144~MHz and 1.4~GHz from a stack of 93 QSOs at $z>5$. The measured median of $-0.21$ is not adopted as the spectral index for the full sample because it is derived from the subset of sources detected in both RACS and VLASS. Requiring a detection in both surveys preferentially selects bright, compact, and relatively flat-spectrum sources. In addition, source variability due to the non-simultaneous observations and the different angular resolutions of RACS and VLASS contribute to the large observed scatter. The dual-detection subset is therefore unlikely to provide a representative estimate of $\alpha_{\rm r}$ for the entire QSO sample. We consequently retain the fiducial value $\alpha_{\rm r}=-0.5$ when calculating radio luminosities and radio loudness. Our results are not sensitive to this assumption: varying $\alpha_{\rm r}$ from $0$ to $-0.8$ changes the number of sources classified as radio loud from 72 to 81, corresponding to $f_{\rm RL}=6.9$--$7.8\%$. This range lies within the 95\% confidence interval of the inferred radio-loud fraction, $f_{\rm RL}=5.9$--$9.1\%$.

\subsection{Radio-loud fraction}
\label{sec:RadioLoudFrac}
The adopted catalog contains 77 radio-loud QSOs among 1045 objects, giving \begin{equation} f_{\rm RL}=\frac{77}{1045}=7.37\%, \end{equation} with a $95\%$ Wilson confidence interval of $5.9$--$9.1\%$. The results for the full sample and for the principal subsamples are summarized in Table~\ref{tab:radio_loud_fraction}. The southern and northern samples give consistent radio-loud fractions of $7.55\%$ and $7.18\%$, respectively ($p=0.91$, two-sided Fisher exact test).
Splitting the sample at its median redshift, $z\simeq 3.3$, gives radio-loud
fractions of $7.66\%$ (522 QSOs) and $7.07\%$ (523 QSOs) in the lower- and
higher-redshift halves ($p=0.72$). Splitting at the median
$M_{1450}\simeq-27.99$ gives $7.84\%$ in the more luminous half (523 QSOs) and $6.90\%$ in the less luminous half (522 QSOs; $p=0.64$). None of these
differences is statistically significant.

\begin{figure}
\centering \includegraphics[width=\columnwidth] {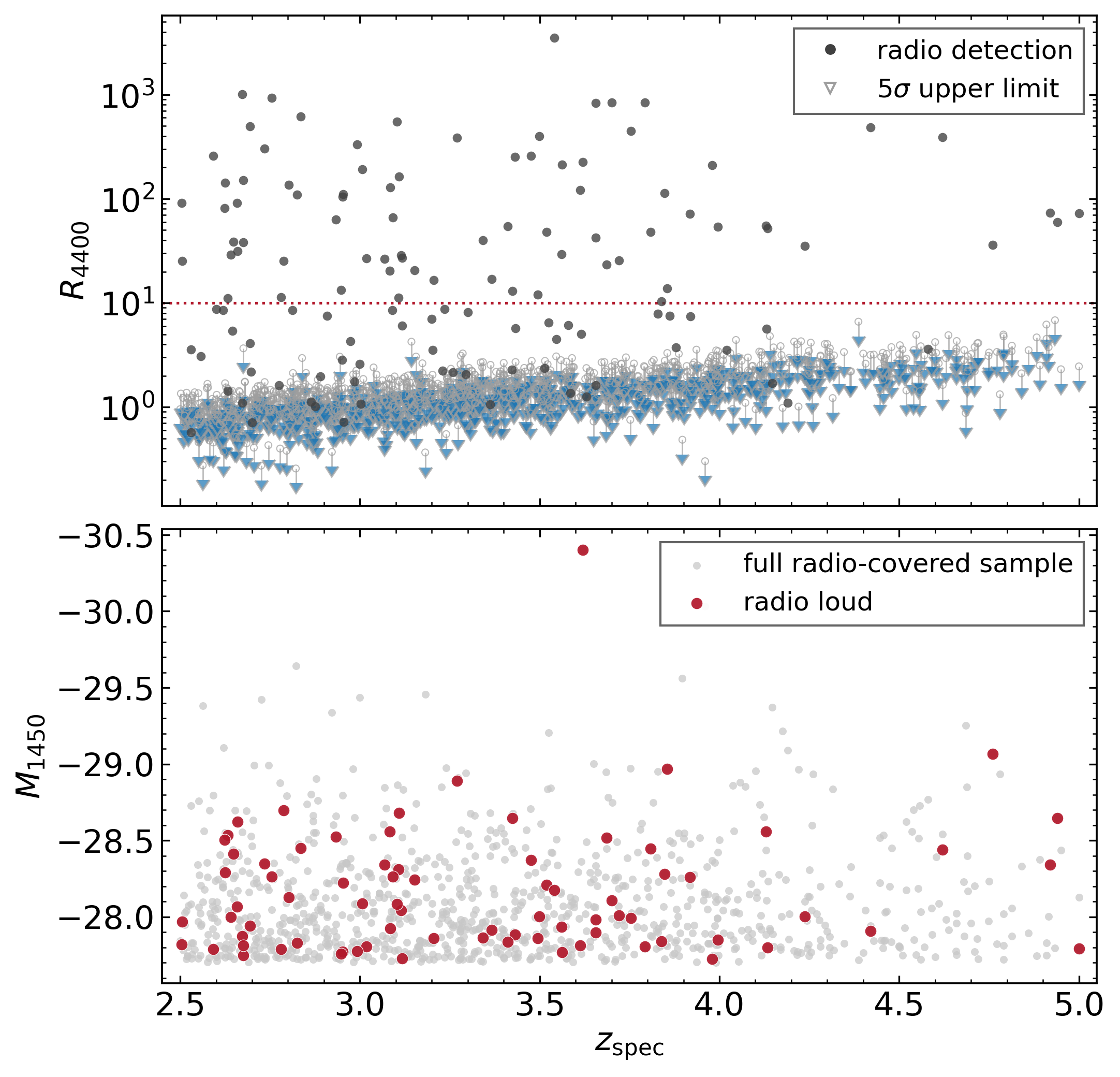}
\caption{Radio properties of the Collection. Upper panel: adopted radio-loudness parameter $R_{4400}$ as a function of spectroscopic redshift. Filled symbols show radio detections, downward arrows indicate $5\sigma$ upper limits, and the horizontal dotted line marks the radio-loudness threshold $R_{4400}=10$. Lower panel: distribution of the adopted radio-loud QSOs in the $M_{1450}$--redshift plane. The full QSO sample is shown in light gray for reference and radio-loud QSOs are highlighted in red.} \label{fig:radio_loudness}
\end{figure}

Figure~\ref{fig:radio_loudness} shows the adopted radio-loudness measurements and upper limits as a function of redshift, together with the location of the radio-loud QSOs in the $M_{1450}$--redshift plane.
\begin{table}
\centering
\caption{Adopted radio-loud fractions for the full sample and principal subsamples.}
\label{tab:radio_loud_fraction}
\begin{tabular}{lrrrr}
\hline\hline

Subsample & $N_{\rm QSO}$ & $N_{\rm RL}$ & $f_{\rm RL}$ & 95\% CI \\ \hline Full sample & 1045 & 77 & 7.37\% & 5.94--9.11\% \\ \hline South, $\mathrm{DEC} < 0\degr$ & 530 & 40 & 7.55\% & 5.59--10.11\% \\ North, $\mathrm{DEC} \geq 0\degr$ & 515 & 37 & 7.18\% & 5.26--9.75\% \\ \multicolumn{5}{r}{Fisher exact test: $p=0.91$} \\ \hline
Lower-redshift & 522 & 40 & 7.66\% & 5.68--10.27\% \\
Higher-redshift & 523 & 37 & 7.07\% & 5.18--9.60\% \\ \multicolumn{5}{r}{Fisher exact test: $p=0.72$} \\
\hline
Lower-luminosity  & 522 & 36 & 6.90\% & 5.02--9.40\%  \\
Higher-luminosity & 523 & 41 & 7.84\% & 5.83--10.46\% \\
\multicolumn{5}{r}{Fisher exact test: $p=0.64$} \\
\hline
\end{tabular}
\tablefoot{Confidence intervals are 95\% Wilson intervals. The quoted $p$ values are from two-sided Fisher exact tests comparing the two groups within each division.}
\end{table}

\subsection{X-ray properties}
\label{sec:xray}
\subsubsection{eROSITA data and adopted classification}

\begin{figure*}
\includegraphics{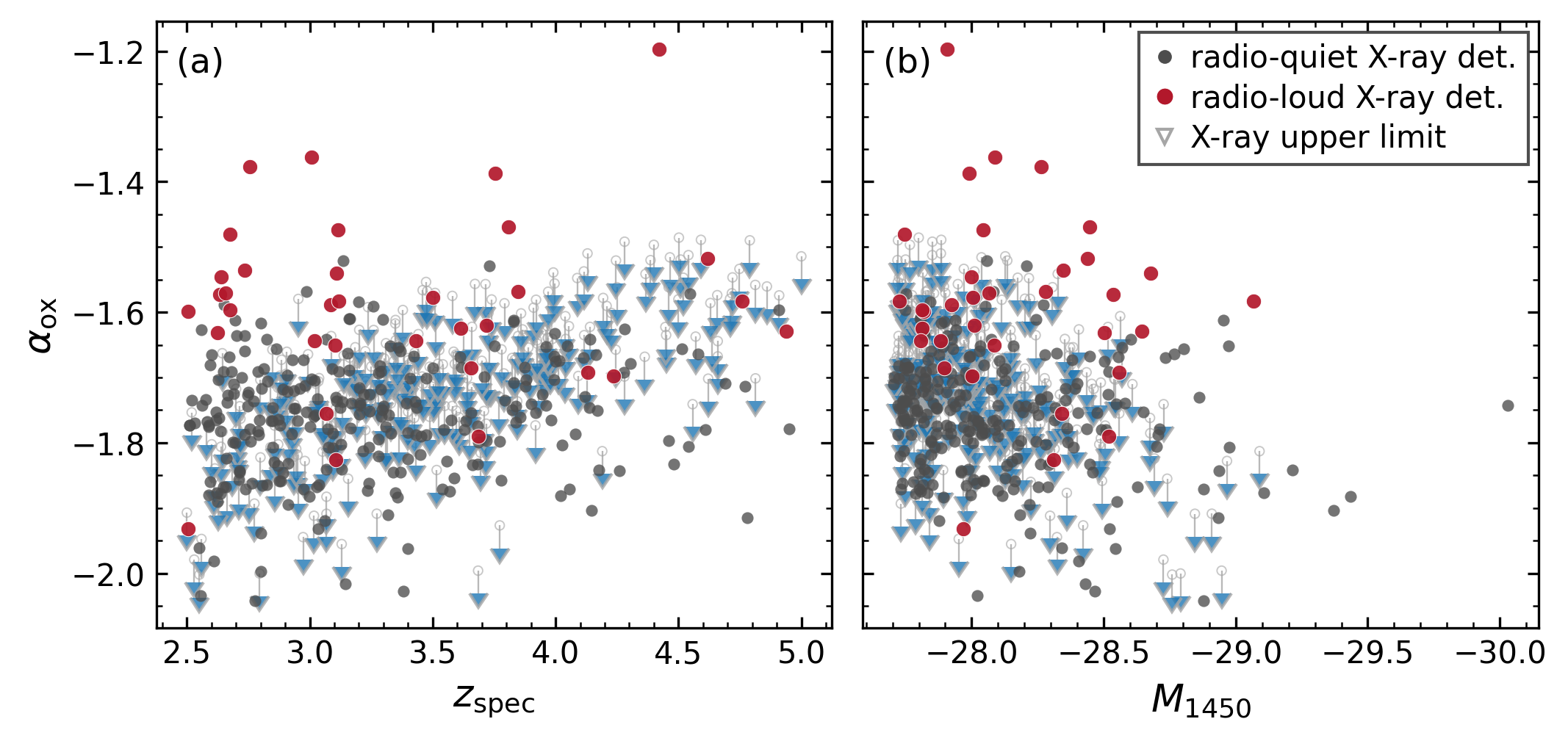}
\caption{ Optical-to-X-ray spectral index of the eROSITA subsample of the Collection. Left: $\alpha_{\rm ox}$ as a function of spectroscopic redshift. Right: $\alpha_{\rm ox}$ as a function of absolute magnitude $M_{1450}$, with more negative values corresponding to higher ultraviolet luminosities. Gray filled circles show radio-quiet X-ray detections, red circles show radio-loud X-ray detections, and downward arrows indicate X-ray upper limits. Catalog associations with ${\rm SEP\_POS}\geq3$ and sources classified as extended by eROSITA are conservatively treated as upper limits. The two panels share the same $\alpha_{\rm ox}$ axis. }
\label{fig:alphaox}
\end{figure*}

We investigated the X-ray properties of the Collection using the cumulative eRASS:3 main-source catalog, based on the first three eROSITA all-sky surveys \citep{eROSITA2026}. The present analysis is restricted to the 536 QSOs lying within the available eRASS:3 footprint. For catalog detections, we adopted the broad-band flux in the $0.2$--$2.3$ keV energy interval. For QSOs without an accepted catalog counterpart, we used the corresponding local X-ray upper limit. We applied a conservative criterion when deciding whether the X-ray emission could be reliably associated with the QSO nucleus. In particular, catalog counterparts with a normalized positional separation
\begin{equation}
{\rm SEP\_POS} = \frac{\Delta\theta}{{\rm POS\_ERR}} \geq 3
\label{eq:sep_pos}
\end{equation}
were treated as upper limits. Sources classified as extended by the eROSITA detection pipeline were also treated as upper limits, since their measured flux may contain a substantial contribution from diffuse emission associated with a group or cluster rather than from the QSO nucleus. The catalog quality flags were used to identify objects requiring additional inspection, but were not by themselves used as automatic rejection criteria. After applying these conservative choices, the final X-ray subsample contains 286 accepted detections and 250 upper limits. The catalog fluxes were converted into monochromatic luminosities at rest-frame 2 keV by assuming an X-ray power-law spectrum with photon index $\Gamma_{\rm X}=2.0$. The catalog flux conversion already includes the standard model-dependent correction for Galactic absorption; no additional position-dependent correction was applied. For a power-law energy spectrum, the monochromatic luminosity was calculated by evaluating the inferred flux density at the observed energy corresponding to rest-frame 2 keV,
\begin{equation}
E_{\rm obs} = \frac{2}{1+z}\ {\rm keV}.
\end{equation}
The optical monochromatic luminosity at 2500~\AA\ was obtained from $M_{1450}$ by adopting the same optical continuum used throughout this work,
\begin{equation}
L_{\nu}\propto\nu^{\alpha_{\rm opt}}, \qquad \alpha_{\rm opt}=-0.7.
\end{equation}
We then defined the optical-to-X-ray spectral index in the usual form,
\begin{equation}
\alpha_{\rm ox} = 0.3838\,
\log_{10}\left[\frac{L_{\nu}(2\,{\rm keV})}{L_{\nu}(2500\,\text{\AA})}
\right].
\label{eq:alphaox}
\end{equation}
With this convention, more negative values correspond to weaker X-ray emission relative to the ultraviolet continuum.
For an X-ray non-detection, the adopted X-ray flux limit translates into an upper limit on $\alpha_{\rm ox}$.
Figure~\ref{fig:alphaox} shows the resulting $\alpha_{\rm ox}$ measurements and upper limits as functions of redshift and $M_{1450}$, with radio-loud and radio-quiet QSOs shown separately.

\subsubsection{The X-ray--UV luminosity relation}

Because $\alpha_{\rm ox}$ depends systematically on ultraviolet luminosity, we first fitted the X-ray--UV relation for the 499 radio-quiet QSOs,
\begin{equation}
\log L_{\nu}(2\,{\rm keV}) = \gamma\log L_{\nu}(2500\,\text{\AA})+\beta.
\label{eq:xuv_relation}
\end{equation}
The fit was performed with a censored Gaussian likelihood, including both X-ray detections and upper limits. Radio-loud QSOs were excluded from this fit because their X-ray emission may contain an additional jet-related component. We obtain
\begin{equation}
\gamma = 0.608, \qquad \beta = 7.887,
\end{equation}
with an effective intrinsic dispersion of $0.254$ dex in $\log L_{\nu}(2\,{\rm keV})$. The sublinear slope implies that the X-ray luminosity increases less rapidly than the ultraviolet luminosity, as normally observed in unobscured QSOs. For each object we used Eq.~(\ref{eq:xuv_relation}) to calculate the expected X-ray luminosity and the corresponding $\alpha_{\rm ox,exp}$. We then defined
\begin{equation}
\Delta\alpha_{\rm ox} = \alpha_{\rm ox} - \alpha_{\rm ox,exp}(L_{2500}).
\label{eq:delta_alphaox}
\end{equation}
This quantity removes the mean ultraviolet-luminosity dependence: $\Delta\alpha_{\rm ox}>0$ identifies objects that are X-ray stronger than an average radio-quiet QSO of the same ultraviolet luminosity, whereas $\Delta\alpha_{\rm ox}<0$ indicates relative X-ray weakness. Upper limits on $\alpha_{\rm ox}$ remain upper limits on $\Delta\alpha_{\rm ox}$.

\subsubsection{X-ray detection fractions and radio dependence}
\label{subsec:Xray_detection_frac}
The accepted X-ray-detection fraction of the full eROSITA subsample is
\begin{equation}
f_{\rm X,det} = \frac{286}{536} = 53.4\%.
\end{equation}
A strong dependence on radio classification is observed. Among the 37 radio-loud QSOs, 34 are detected in X-rays, corresponding to $f_{\rm X,det,RL}=91.9\%$. In contrast, 252 of the 499 radio-quiet QSOs are detected, giving $f_{\rm X,det,RQ}=50.5\%$. A two-sided Fisher exact test gives an odds ratio of 11.1 and $p=2.4\times10^{-7}$. The reverse Kaplan--Meier median residual for the radio-quiet population is
\begin{equation}
\widetilde{\Delta\alpha}_{\rm ox,RQ}=0.012,
\end{equation}
consistent with zero for practical purposes. Radio-loud QSOs instead have
\begin{equation}
\widetilde{\Delta\alpha}_{\rm ox,RL}=0.192.
\end{equation}
The difference between the two populations is significant in a permutation test, with $p=3.3\times10^{-4}$. The corresponding relative X-ray enhancement is
\begin{equation}
\frac{(L_{\rm X}/L_{\rm UV})_{\rm RL}}{(L_{\rm X}/L_{\rm UV})_{\rm RQ}}
= 10^{(\widetilde{\Delta\alpha}_{\rm ox,RL}-\widetilde{\Delta\alpha}_{\rm ox,RQ})/0.3838}
\simeq 3.0.
\label{eq:rl_xray_enhancement}
\end{equation}
Thus, at fixed ultraviolet luminosity, a typical radio-loud QSO in the Collection is approximately three times stronger in X-rays than a radio-quiet QSO. A censored regression using the 80 QSOs with a measured, rather than upper-limit, value of $R_{4400}$ also shows a strong continuous dependence,
\begin{equation}
\frac{d\Delta\alpha_{\rm ox}}{d\log_{10}R_{4400}} = 0.117,
\end{equation}
with $p=5.0\times10^{-11}$. This corresponds approximately to a factor of two increase in relative X-ray strength for every decade increase in radio loudness. After removing the ultraviolet-luminosity dependence, the two optical-luminosity halves have similar residual distributions, with median $\Delta\alpha_{\rm ox}=0.028$ and $0.010$ for the less and more luminous halves, respectively. The redshift-half comparison is also not significant, with a permutation probability $p=0.22$, although a continuous censored regression gives a positive slope $d\Delta\alpha_{\rm ox}/dz=0.035$ with $p=0.0010$. No significant dependence on eROSITA exposure is detected ($p=0.14$). A modest North--South difference remains, with median $\Delta\alpha_{\rm ox}=0.038$ in the North and $0.008$ in the South ($p=0.02$).

A systematic caveat concerns the assumed photon index
$\Gamma_X = 2.0$. Radio-loud AGN tend to have harder X-ray
spectra, $\Gamma_X \approx 1.5$--$1.7$ \citep[e.g.,][]{Zhu2020},
owing at least partly to radio-linked emission. For a source with a true photon index $\Gamma_{\rm X}=1.6$, adopting $\Gamma_{\rm X}=2.0$ changes the inferred rest-frame 2-keV luminosity by a factor proportional to $(1+z)^{0.4}$. At the median redshift $z\simeq3.1$ of the radio-loud subsample, this factor is approximately 1.8, corresponding to about 0.26 dex in $\log L_{\rm X}$ and 0.10 in $\alpha_{\rm ox}$. The observed median $\Delta\alpha_{\rm ox,RL}=0.192$ therefore remains positive, but its quantitative interpretation depends appreciably on the assumed X-ray spectrum. A photon-index-resolved analysis is required to determine the intrinsic radio-linked X-ray enhancement more accurately.

\section{Discussion}
\subsection{The bright end of the QSO luminosity function}
\label{subsec:discLFUN}
Our bright-end slope $\beta=-3.84\pm0.09$ can be compared with the \(z\simeq4\) LF analysis of \citet{Boutsia2026}, who combine QUBRICS bright QSOs, DESI DR1 intermediate-luminosity objects, and JWST faint AGN constraints to fit a full double power-law luminosity function over more than ten magnitudes in luminosity. Their best-fit bright-end slope is \(\beta=-3.80^{+0.28}_{-0.37}\), fully consistent with our \(\beta=-3.84\). The agreement is noteworthy because the two analyses are methodologically different: \citet{Boutsia2026} fit a full double power law to binned LF points spanning the bright end, the knee, and the faint end, whereas here we deliberately restrict the analysis to the bright tail and infer the slope from an unbinned likelihood, without imposing assumptions on \(M^\ast_{1450}\) or on the faint-end slope.
The two measurements are therefore complementary. The present analysis provides a statistically efficient description of the bright tail and of its evolution over \(2.5<z \le 5\), while \citet{Boutsia2026} provides the most complete \(z\simeq4\) determination of the full AGN LF, including a refined estimate of the knee \(M^\ast_{1450}\).

Our $\beta = -3.84 \pm 0.09$ is furthermore consistent with independent determinations from other wide-area surveys spanning the same redshift interval. At $2.8 < z < 4.5$, \citet{Schindler2019} derived the bright-end slope $\beta=-4.1\pm 0.2$ from the Extremely Luminous Quasar Survey (ELQS)
using SDSS, 2MASS, and WISE photometry,
fully consistent with our value.
\citet{Onken2022} obtained $\beta = -3.60 \pm 0.37$ from the SkyMapper Southern Quasar
Survey at $4.7 <z <5.4$, shallower but consistent within $1 \sigma$, hinting at a flattening of the bright-end slope above $z \approx 4.5$ that is, however, not  statistically significant. At lower redshifts, $2.2 < z < 3.5$, \cite{Ross2013} characterized the bright-end slope from SDSS-III BOSS data, finding  $\beta = -3.51^{+0.09}_{-0.18}$ (Stripe 82 LEDE fit), a comparably steep value that smoothly connects to our higher-redshift range.
Near $z\sim5$, \citet{Yang2016} found $\beta=-3.58\pm0.24$ at
$4.7\leq z<5.4$ from SDSS and WISE photometry, and \citet{McGreer2013} found a
steep slope at $4.7<z<5.1$ ($\beta<-3.1$ at 95\% confidence). The compilation
of \citet{Pan2022} gives $\beta\approx-3.7$ at $3.5<z<5.0$,
whereas \citet{Yin2026}, at $1<z<3.5$, find $\beta\approx-3.0$ to $-3.3$ in
individual redshift bins and $\beta\approx-3.8$ from their global evolution
models, the latter in close agreement with our value.
Taken together, the available measurements are consistent with a steep bright-end slope, $\beta\simeq-3.5$ to $-4.1$, over $2.5<z\leq5$, without compelling evidence for evolution.
The earlier QUBRICS determination of \citet{Boutsia2021}
is in excellent agreement with the present analysis, confirming the stability of this result as the sample grows.

The rejection of a constant $\gamma$ (Sect.~\ref{subsec:lf_results_norm}) does not contradict the pure-density-evolution interpretation often adopted for high-redshift QSO LFs;
it shows that, at the precision of the full Collection, the evolution of the bright-end normalization is not a single power law in $1+z$ over $2.5<z\leq5.0$.
The binned normalizations suggest relatively mild evolution up to $ z \sim 3.5$, followed by a sharper decline at $z \geq 4$.
For comparison with studies that parametrize the density evolution as
$\Phi\propto10^{kz}$, our single-$\gamma$ model implies an effective slope
$k_{\rm eff}=\gamma/[(1+z_{\rm med})\ln10]\approx-0.27$ at the sample median
$z_{\rm med}\simeq3.5$, shallower than $k\approx-0.4$ found by
\citet{Schindler2019} at $2.8\leq z\leq4.5$ and than the fixed value
$k=-0.47$ adopted by \citet{Yang2016} and \citet{Onken2022}. Between our two
higher-redshift intervals, however, the normalization decreases by 0.45~dex
over $\Delta z\simeq1$ (Table~\ref{tab:bright_lf_fits}), i.e., $k\simeq-0.45$, in agreement with these
studies: the single-$\gamma$ average is diluted by the mild evolution at
$z<3.5$.

A further systematic that should be considered is the assumed completeness. Throughout this
work we adopt the overall spectroscopic completeness $C_{\rm QU} = 0.82$ from
\cite{Porru2026},
which, as discussed in Sect.~\ref{sec:collection}, shows no significant redshift dependence.
If, however, the true completeness were to decline with increasing redshift, the corrected normalization would be correspondingly higher at $z > 4$, alleviating the inferred density decline.
A redshift-dependent completeness at the level $\Delta C(z) \sim 0.10$ between
$z = 2.5$ and $z = 4.5$ would shift the high-redshift normalization by $\sim 0.05$ dex, comparable to the statistical uncertainty of the high-redshift bin but well below the observed 0.45 dex drop from the $z \sim 3.5$ to the $z \sim 4.5$ bin (Table~\ref{tab:bright_lf_fits}). A redshift-dependent incompleteness cannot therefore fully account for the observed decline and would have to be implausibly large ($\Delta C > 0.5$) to do so.
Moreover, since the classifier recall is, if anything, higher at $z>3$
\citep{Calderone2024}, a residual redshift dependence would steepen rather
than flatten the inferred decline. Deeper spectroscopic reference samples
will be needed to calibrate the completeness directly at the faint end for
$z>4$.

Figure~\ref{fig:LF_comparison} places the QUBRICS bright-end LF in the context of
recent measurements. The three solid curves are the unbinned QUBRICS fits with a
common bright-end slope and independent normalizations. The slope agrees with the
steep values found in recent $z > 3.5$ studies, while the vertical displacement of
the curves traces the decline in the space density of the most luminous QSOs with
redshift. Note that \cite{Pan2022} is a compilation of several surveys, and the
\cite{Grazian2022} curve is the \cite{Boutsia2021} model extrapolated to
$z \approx 4.75$, not an independent measurement. At $z = 3.8$ and $4.25$ the
\cite{Pan2022} models lie $\sim0.4$--$0.5$\,dex below the QUBRICS curves. Their
double power-law fits are constrained mainly by fainter QSOs, so the extrapolated
bright-end normalization depends on the adopted knee $M^*_{1450}$; the QUBRICS
Collection, at $M_{1450} \leq -27.7$, lies more than a magnitude brighter than the
knee \citep{Boutsia2026} and is insensitive to it.
In addition, \citet{Pan2022} derive $M_{1450}$ from the continuum, whereas
Eq.~(\ref{eq:Kcorr}) converts the broad-band magnitude, which includes emission-line flux,
as if it were pure continuum; part of the discrepancy, possibly up to
$\sim0.2$~dex, may arise from this difference (Sect.~\ref{subsec:filter_selection}).

Three caveats apply.
First, residual dependences of the completeness on magnitude, sky position, or color cannot be excluded (see above).
Second, only known strongly lensed QSOs have been corrected;
unidentified small-separation lenses would bias the bright tail upward. Third,
the global model assumes that magnitude and redshift dependences are separable;
its rejection by the predictive check may reflect either curvature in the
density evolution or luminosity-dependent evolution. Alternative forms
(broken, quadratic, or exponential density evolution), combined with a forward
model of the selection function, should be tested in future work.

\subsection{Lensing}
Strong lensing is also a useful diagnostic of the shape of the QSO
luminosity function. The lensing probability depends sensitively on the
slope of the bright end through magnification bias, and the lack, or
presence, of multiple-image systems can therefore be used to constrain the
intrinsic luminosity function. This argument was already exploited by
\citet{Wyithe2004}, who used lensing statistics to constrain the bright-end
slope of the $z\simeq 6$ QSO luminosity function, and remains relevant in
more recent analyses of high-redshift lensed-quasar samples
\citep{Yue2022}. Conversely, highly magnified systems allow one to probe
intrinsically fainter QSOs than would otherwise be accessible in a purely
flux-limited survey, providing a complementary handle on the intrinsic QSO
population below the nominal luminosity threshold of the sample.

The nine known lensed systems (Sect.~\ref{sec:lensing_magnification}; $f_{\rm lens}=0.85\%$) set a lower
limit on the lensed fraction among the most luminous QSOs at $2.5<z\leq5$. A
homogeneous search with high-angular-resolution imaging would identify
unresolved and small-separation lenses, constrain the intrinsic bright tail of
the luminosity function, and test the magnification-bias predictions
discussed above. The QUBRICS Collection is a natural parent sample for such a
program.

\subsection{Radio}

The radio-loud fraction derived for the Collection, $f_{\rm RL}=7.37\%$, is consistent with previous measurements for luminous high-redshift quasars. In particular, \citet{Lah2023} obtained $f_{\rm RL}=8.5\pm2.9\%$ for an ultraluminous sample at $4.4<z<5.2$, while investigations at $z\simeq6$ generally report fractions of a few to approximately ten percent, albeit with substantially larger uncertainties \citep{Banados2015,Liu2021,Keller2024}.
At $2.8\leq z\leq4.5$, \citet{Schindler2019} found
$f_{\rm RL}=9.3\pm1.2\%$ for the ELQS-N QSOs with $m_i\leq18.0$, consistent
with our value.

Our results are also qualitatively consistent with the redshift and luminosity dependence reported by \citet{Jiang2007} and \citet{KratzerRichards2015}, according to which the radio-loud fraction decreases with increasing redshift and increases with optical luminosity. In the Collection, the lower- and higher-redshift halves have radio-loud fractions of $7.66\%$ and $7.07\%$, respectively, while the less and more optically luminous halves yield $6.90\%$ and $7.84\%$. Although both differences have the expected sign, neither is statistically significant: two-sided Fisher exact tests give $p=0.72$ for the redshift comparison and $p=0.64$ for the luminosity comparison. These comparisons should also be interpreted in the context of the selection functions of the optical and radio surveys. In a flux-limited optical sample, redshift and luminosity are correlated, making their separate effects on the radio-loud fraction difficult to establish without a substantially larger sample or a joint multivariate analysis. Radio flux-density limits, frequency-dependent source spectra, angular resolution, variability, and the treatment of non-detections and multi-component radio sources may introduce additional differences among literature measurements. In the present analysis, these effects are mitigated by using local $5\sigma$ radio limits, including integrated flux densities and multiple radio components where appropriate, and combining the RACS and VLASS classifications with a deterministic hemispheric prescription. The excellent agreement between the two surveys in their common region, where the binary classifications coincide for $98.8\%$ of the QSOs, indicates that survey-dependent systematics are unlikely to dominate the inferred total radio-loud fraction. We finally stress that even the less luminous QUBRICS subsample, with a median $M_{1450}\simeq-27.82$, remains considerably more luminous than the faint high-redshift quasars targeted by deep VLA observations, which extend to $M_{1450}\gtrsim-25$ \citep{Liu2021}. The radio-loud fraction of this genuinely fainter population is still poorly constrained because of the small number of objects with sufficiently deep radio data. The QUBRICS results therefore give a radio-loud fraction of $7.4\%$ (95\%
interval 5.9--9.1\%) among luminous high-redshift QSOs, with no statistically
significant dependence on redshift or optical luminosity.

\subsection{X-ray emission and radio dependence} \label{sec:discussion_xray}
The X-ray properties of the Collection broadly reproduce the established relation between ultraviolet and X-ray emission in quasars. For the radio-quiet population we measure $\gamma=0.608$ in the relation $L_{\rm 2\,keV}\propto L_{2500}^{\gamma}$. The sublinear slope implies that the most ultraviolet-luminous QSOs are relatively weaker in X-rays, even though their absolute X-ray luminosities remain high.
The measured slope is close to the canonical value $\gamma\simeq0.6$ and agrees with recent determinations of the X-ray--UV relation, including analyses of optically selected eROSITA quasars \citep{Lusso2017,Sacchi2025}.
The effective dispersion of $0.254$ dex is somewhat larger than the $\simeq0.2$ dex reached in carefully controlled eROSITA samples, but this is not unexpected for the Collection. The optical and X-ray observations are non-simultaneous, the sample extends to higher redshift, and the conversion to rest-frame 2 keV relies on a common spectral model rather than on individual X-ray spectroscopy. Variability, orientation, absorption, and the heterogeneous epochs of the optical and X-ray measurements can all contribute to the observed scatter. The removal of the mean luminosity dependence through $\Delta\alpha_{\rm ox}$ is important for interpreting the subsamples. In particular, the difference previously visible between the raw $\alpha_{\rm ox}$ distributions of the two luminosity halves largely disappears in $\Delta\alpha_{\rm ox}$. This indicates that the raw luminosity dependence is predominantly the expected consequence of the nonlinear X-ray--UV relation, rather than evidence for a separate physical change at the highest luminosities probed by QUBRICS. The strongest residual dependence is associated with radio emission.
Radio-loud QSOs are approximately three times stronger in X-rays at fixed ultraviolet luminosity and have a much higher X-ray detection fraction (Sect.~\ref{subsec:Xray_detection_frac}).
Moreover, $\Delta\alpha_{\rm ox}$ increases continuously with $R_{4400}$, rather than showing only a binary offset between the two radio classes. These results are consistent with an additional X-ray contribution in radio-loud QSOs whose fractional importance increases with radio loudness. The present data do not by themselves determine the physical origin of this contribution or distinguish between emission originating at the base of the jet, beamed nuclear emission, or a more extended inverse-Compton component. The interpretation of a possible redshift dependence is less straightforward. The comparison between the two equal-number redshift halves does not reveal a significant difference in $\Delta\alpha_{\rm ox}$, whereas a continuous censored regression gives a formally significant positive trend with redshift.
Recent studies of carefully selected quasar samples generally find little or no significant redshift evolution in the X-ray--UV relation \citep{Lusso2017,Sacchi2025}.
The QUBRICS trend should therefore be regarded as provisional. In the present optically selected sample, redshift and ultraviolet luminosity are correlated, while the X-ray censoring fraction increases considerably toward higher redshift. A definitive test will require a joint censored model of $L_{\rm 2\,keV}$ as a function of both $L_{2500}$ and redshift, together with an explicit treatment of the eROSITA sensitivity function. A modest North--South difference is also present after correcting for ultraviolet luminosity. The amplitude corresponds to only about a 20\% difference in relative X-ray strength and is not accompanied by a statistically significant dependence on eROSITA exposure. We do not interpret this offset as evidence for a physical hemispheric anisotropy. Differences in redshift distribution, Galactic column, radio-survey coverage, optical selection, and eROSITA sensitivity may all contribute. The hemispheric comparison is therefore best regarded as a diagnostic of residual survey systematics. Finally, the principal results are stable under the conservative treatment of sources with uncertain positional associations and of extended eROSITA detections. Reclassifying these cases as upper limits reduces the risk that unrelated, blended, group, or cluster emission is assigned to the QSO nucleus. The persistence of the canonical X-ray--UV slope and of the strong radio-linked X-ray enhancement indicates that neither conclusion is driven by the most ambiguous catalog associations.

\section{Conclusions}
\label{sec:conclusions}

We have presented the QUBRICS parent catalog of 1054 entries, representing 1053 highly luminous, spectroscopically confirmed QSOs at $2.5<z\leq5.0$, selected with $M_{1450}\leq-27.7$ and $|b|>30\degr$.
After consolidating the duplicated images of one lensed system, correcting the known lenses for macro-magnification, and applying the intrinsic-luminosity threshold, 1045 QSOs enter the statistical analyses.
Homogeneous absolute magnitudes were derived from the observed passband closest to rest-frame 1450~\AA, using survey-dependent representative wavelengths and a common power-law continuum. We adopted the global QUBRICS completeness estimate $C_{\rm QU}=0.82$ and corrected the luminosities of known strongly lensed systems for their estimated macro-magnifications.

The Collection was used both to determine the bright end of the QSO luminosity function and to characterize the incidence of strong lensing and the radio and X-ray properties of the most luminous QSOs. Our principal results can be summarized as follows.
\begin{enumerate}
\item We identify nine distinct known strongly lensed QSOs, corresponding to a raw lensing fraction of
\begin{equation}
f_{\rm lens}=\frac{9}{1053}=0.85\%.
\end{equation}
This value should be regarded as a lower limit because the identification is based on previously reported systems and
no homogeneous high-angular-resolution search, e.g., with VLT/ERIS, has yet been carried out over the full Collection.

\item We measured the bright end of the QSO luminosity function directly from the unbinned $M_{1450}$ distribution, using an inhomogeneous Poisson likelihood, obtaining $B_{\rm all}=1.135\pm0.035$ ($\beta=-3.84\pm0.09$), consistent with a single value over the full redshift interval $2.5<z\leq5.0$.
Allowing the slope to vary independently in the three redshift intervals produces only $\Delta(2{\rm NLL})=1.89$ for two additional parameters, corresponding to $p_{\rm LRT}\simeq0.39$. We therefore find no statistically significant evidence for evolution of the bright-end slope.

\item The global luminosity-function model gives a normalization at the adopted reference magnitude and redshift of
\begin{equation}
\log_{10} \Phi(M_{1450}=-28.1,z=3.5) = -8.715\pm0.014,
\end{equation}
where $\Phi$ is expressed in ${\rm Mpc}^{-3}\,{\rm mag}^{-1}$. In linear units, this corresponds to
\begin{equation}
\Phi(M_{1450}=-28.1,z=3.5) = (1.93\pm0.06)\times10^{-9}\, {\rm Mpc}^{-3}\,{\rm mag}^{-1}.
\end{equation}
The normalization changes only mildly between $z\simeq2.75$ and $z\simeq3.5$, but decreases by a factor of approximately 3.3 by $z\simeq4.5$.

\item A global density-evolution model of the form
\begin{equation}
\Phi(M,z)\propto \left(\frac{1+z}{4.5}\right)^\gamma 10^{B(M-M_{\rm p})}
\end{equation}
gives $\gamma=-2.80\pm0.21$, confirming a significant decline in the space density of luminous QSOs with increasing redshift. However, the simulation-based predictive check gives $p_{\rm pred} < 2\times10^{-4}$ for a model with one constant value of $\gamma$. The discrepancy is driven primarily by the redshift distribution. Thus, the average decline is well established, but its detailed evolution is not adequately represented by a single power law in $1+z$ over the full interval.

\item The measured slope, $\beta=-3.84\pm0.09$, agrees with the complementary $z\simeq4$ determination of \citet{Boutsia2026}, based on a double-power-law fit combining QUBRICS, DESI, and JWST constraints. The agreement is noteworthy because the two analyses use different luminosity ranges and statistical methods. The present measurement isolates the bright tail and follows its evolution over $2.5<z\leq5.0$, while the analysis of \citet{Boutsia2026} constrains the complete luminosity function, including its knee and faint end.

\item Combining RACS-mid and VLASS measurements, including local $5\sigma$ upper limits, we find 77 radio-loud QSOs and a radio-loud fraction
\begin{equation}
f_{\rm RL}=7.37\%,
\end{equation}
with a 95\% confidence interval of $5.94$--$9.11\%$. No statistically significant variation is detected with redshift, optical luminosity, or hemisphere.

\item Within the eROSITA eRASS:3 footprint, 286 of 536 QSOs are accepted as X-ray detections. For the 499 radio-quiet QSOs, the X-ray--UV relation is
\begin{equation}
\log L_\nu(2\,{\rm keV}) = 0.61\,\log L_\nu(2500\,\text{\AA}) + 7.89,
\end{equation}
with an effective intrinsic dispersion of 0.25~dex.
Radio-loud QSOs have an X-ray detection fraction of $92\%$, compared with $50\%$ for radio-quiet QSOs, and are approximately three times stronger in X-rays at fixed ultraviolet luminosity. The continuous increase of $\Delta\alpha_{\rm ox}$ with $R_{4400}$ further supports an association between radio loudness and enhanced X-ray emission.

\end{enumerate}

The QUBRICS Collection therefore provides a statistically controlled reference sample for the rarest and most luminous QSOs during the epoch of peak black-hole accretion activity.

The absence of significant bright-end slope evolution, together with the more rapid decline of the normalization beyond $z\simeq3.5$, provides a stringent observational constraint on models of the formation and evolution of the most massive active black holes. At the same time, the radio and X-ray measurements offer a homogeneous multiwavelength characterization of this extreme population. Future developments should include a homogeneous search for unresolved and small-separation gravitational lenses, a forward model of the magnitude-, redshift-, and position-dependent QUBRICS selection function, and joint modeling of the optical, radio, and X-ray censoring and sensitivity limits. These improvements will refine the luminosity-function constraints and strengthen their interpretation in terms of high-redshift SMBH growth and AGN evolution.

\section*{Data availability}
Table~\ref{tab:main_catalog} is only available in electronic form at the CDS via anonymous ftp to \url{cdsarc.u-strasbg.fr} (130.79.128.5) or via \url{http://cdsweb.u-strasbg.fr/cgi-bin/qcat?J/A+A/}.

\begin{acknowledgements}
Andrea Grazian, Stefano Cristiani, Andrea Trost, Valentina D'Odorico, Giorgio Calderone, and Matteo Porru acknowledge the financial support of the INAF GO/GTO Grant 2023 ``Finding the Brightest Cosmic Beacons in the Universe with QUBRICS'' (PI Grazian), and of the Italian Ministry of Education, University, and Research with PRIN 201278X4FL and the ``Progetti Premiali'' funding scheme.
Stefano Cristiani is partly supported by the INFN PD51 INDARK grant.
The work of Konstantina Boutsia is supported by NOIRLab, which is managed by the Association of Universities for Research in Astronomy (AURA) under a cooperative agreement with the U.S. National Science Foundation.

Based in part on observations obtained at the Southern Astrophysical
Research (SOAR) telescope, which is a joint project of the
Minist\'erio da Ci\^encia, Tecnologia e Inova\c{c}\~oes (MCTI/LNA)
do Brasil, the U.S.\ National Science Foundation NOIRLab, the
University of North Carolina at Chapel Hill (UNC), and Michigan
State University (MSU).

Based in part on observations obtained through the Astronomical Event Observatory Network (AEON), a joint endeavor of the Las Cumbres Observatory and of NSF NOIRLab, which is managed by the Association of Universities for Research in Astronomy (AURA) under a cooperative agreement with the U.S. National Science Foundation.

\end{acknowledgements}

\begin{appendix}

\section{The QUBRICS catalog}
\label{appendix:main_catalog}
\begin{sidewaystable*}
\centering
\caption{Fundamental and multiwavelength properties of the QUBRICS Collection.}
\label{tab:main_catalog}
\resizebox{\textwidth}{!}{%
\begin{tabular}{lrrcccccccccccc}
\hline\hline
Name & RA & Dec. & $z_{\rm spec}$ & $M_{1450}^{\rm obs}$ & $M_{1450}^{\rm int}$ & Lens & $\mu$ & $S_{\rm RACS}$ & $S_{\rm VLASS}$ & $F_{\rm X,eROSITA}$ & RL & $R_{4400}$ & $R_{2500}$ & $\alpha_{\rm ox}$ \\
 & (deg) & (deg) & & (mag) & (mag) & & & (mJy) & (mJy) & ($10^{-14}$ cgs) & & & & \\
\hline
J000011.44-331050.7 & 0.04765 & -33.18076 & 3.106 & -27.80 & -27.80 & N & 1.0 & $< 0.752$ & $< 0.7$ & \ldots & N & $< 1.39$ & $< 2.06$ & \ldots \\
J000140.57+070954.0 & 0.41905 & 7.16500 & 3.253 & -27.75 & -27.75 & N & 1.0 & $< 0.855$ & $< 0.753$ & \ldots & N & $< 2.33$ & $< 3.47$ & \ldots \\
J000209.76-605907.2 & 0.54066 & -60.98532 & 2.664 & -27.96 & -27.96 & N & 1.0 & $< 1.27$ & \ldots & $< 2.71$ & N & $< 1.43$ & $< 2.12$ & $< -1.866$ \\
J000231.19+132209.8 & 0.62996 & 13.36938 & 2.735 & -27.75 & -27.75 & N & 1.0 & $< 0.989$ & $< 0.795$ & \ldots & N & $< 1.74$ & $< 2.58$ & \ldots \\
J000322.95-260318.3 & 0.84564 & -26.05508 & 4.101 & -28.97 & -28.97 & N & 1.0 & $< 0.874$ & $< 0.736$ & \ldots & N & $< 0.96$ & $< 1.42$ & \ldots \\
J000326.87-325207.5 & 0.86196 & -32.86876 & 3.808 & -27.86 & -27.86 & N & 1.0 & $< 0.852$ & $< 1.27$ & \ldots & N & $< 2.18$ & $< 3.23$ & \ldots \\
J000339.15+203125.7 & 0.91312 & 20.52382 & 2.944 & -27.73 & -27.73 & N & 1.0 & $< 1.02$ & $< 1.18$ & \ldots & N & $< 3.05$ & $< 4.53$ & \ldots \\
J000447.02+114719.8 & 1.19593 & 11.78882 & 4.030 & -27.89 & -27.89 & N & 1.0 & $< 0.934$ & $< 0.792$ & \ldots & N & $< 3.30$ & $< 4.91$ & \ldots \\
J000448.27-415728.1 & 1.20113 & -41.95782 & 2.747 & -28.15 & -28.15 & N & 1.0 & $< 0.932$ & \ldots & $6.41$ & N & $< 0.94$ & $< 1.39$ & $-1.740$ \\
J000458.06-380456.4 & 1.24191 & -38.08234 & 4.140 & -27.90 & -27.90 & N & 1.0 & $< 0.8$ & $< 0.957$ & $3.53$ & N & $< 2.30$ & $< 3.42$ & $-1.638$ \\
\hline
\end{tabular}}
\tablefoot{The table lists the 1054 catalog entries representing 1053 distinct QSOs. The columns give the QUBRICS source name, J2000 coordinates, spectroscopic redshift, observed and lensing-corrected absolute magnitudes at 1450~\AA, lens flag and adopted total macro-magnification, RACS-mid and VLASS radio flux densities, adopted eROSITA 0.2--2.3~keV flux, adopted radio-loud classification and radio-loudness parameters at 4400 and 2500~\AA, and optical-to-X-ray spectral index. Radio flux densities are in mJy; eROSITA fluxes are in units of $10^{-14}$ erg cm$^{-2}$ s$^{-1}$. The symbol ``$<$'' denotes an upper limit and \ldots\ denotes unavailable or out-of-footprint information. The first ten entries are shown; the complete table is available at the CDS.
For unlensed QSOs, $M_{1450}^{\rm int}=M_{1450}^{\rm obs}$ and $\mu=1$. Radio fluxes are measured integrated flux densities for detections and 5$\sigma$ limits for non-detections.
The RL column gives the adopted binary classification obtained with the hemispheric RACS--VLASS prescription of Sect.~\ref{sec:RadioLoud}; the complete table also reports whether the classification is based on a detection or an upper limit.
The complete table provides the adopted macro-magnification, the separate RACS and VLASS flux densities and radio-loudness measurements, the adopted survey, adopted $R_{4400}$ and $R_{2500}$ values and limit flags, the adopted radio class and its basis, the eROSITA flux or upper limit, and $\alpha_{\rm ox}$ with its limit flag.
For J2244$-$0550 the lensing-corrected magnitude is given only for the first image entry, which carries the combined flux of both images.
}
\end{sidewaystable*}

\end{appendix}
\end{document}